# Electrically and Optically Induced Fractional Hybrid-Layer Generalized Wigner Crystals in Moiré Heterostructures

Yuanlong Guo[1], Yongkang Jian[1], Xiangzhi Hong[1], Yang Chen[1], Takashi Taniguchi[2], Kenji Watanabe[3], Baigeng Wang[1], Erfu Liu[1*]

[1]School of Physics, National Laboratory of Solid State Microstructures, and Collaborative Innovation Center for Advanced Microstructures, Nanjing University, Nanjing, China.

[2]Research Center for Materials Nanoarchitectonics, National Institute for Materials Science, 1-1 Namiki, Tsukuba 305-0044, Japan.

[3]Research Center for Electronic and Optical Materials, National Institute for Materials Science, 1-1 Namiki, Tsukuba 305-0044, Japan.

[*]Contact author: erfuliu@nju.edu.cn

**Abstract:**

Optical excitation can generate excitons or carriers that interact with existing charge configurations to form new correlated phases. These states often exhibit nonequilibrium behavior and manifest phenomena such as interlayer excitonic insulator, Fermi-Bose mixed phases, magnetism, and even superconductivity. Here, we present signatures of electrically and optically induced hybrid-layer correlated states at both integer and fractional fillings in moiré heterostructures. Under an external electric field, the hybrid-layer correlated states can be interpreted as interlayer excitonic insulators at total fillings of 1/4, 1/3, 2/3, and 1. Near zero electric field, electrons from light-generated hot excitonic or electron-hole populations are trapped by the vacancylike charge configurations in the moiré layer, while the remaining holes contribute to positive trion formation, manifesting a filling-selective nonequilibrium hybrid-layer response. Our results pave the way for the future exploration of complex interlayer correlated states.

The moiré superlattice arises from lattice mismatch and/or twist angle between two stacked materials, such as graphene, hexagonal boron nitride (hBN), and transition metal dichalcogenides. The resulting strong correlation effects produce the Mott insulator, generalized Wigner crystal, superconductivity, kinetic magnetism, and collective bosonic correlated states [1-23]. In single-layer generalized Wigner crystals, electrons form a lattice structure at fractional moiré fillings, such as $\nu_{\mathrm{m}} = 2/3$ in Fig. 1(a) [5-9]. When $\nu_{\mathrm{m}} < 2/3$, some unoccupied sites can be interpreted as vacancylike holes from the perspective of the generalized Wigner crystal [lower panel of Fig. 1(a)]. When an additional monolayer transition metal dichalcogenide is placed in proximity to the moiré layer and an external electric field is applied, both layers can host electrons [Fig. 1(b)]. The total filling factor $\nu_{\mathrm{t}}$ is the sum of the moiré filling factor $\nu_{\mathrm{m}}$ and the monolayer filling factor $\nu_{\mathrm{W}}$. Assuming a moiré periodicity of 8 nm and an interlayer separation of 4 nm, the nearest distance between electrons in different layers is approximately 9 nm, comparable to the moiré lattice constant [lower panel of Fig. 1(b)]. The interlayer and intralayer Coulomb energies can therefore be comparable. At a total filling $\nu_{\mathrm{t}} = 2/3$, the bilayer system may still stabilize a hybrid-layer generalized Wigner crystal, driven by strong interlayer Coulomb interactions.

Photoexcited excitons or carriers can induce interlayer excitonic insulators, Fermi-Bose mixed phases, magnetism, and even superconductivity [24-34]. As illustrated in Fig. 1(c), optical excitation can generate hot excitonic or electron-hole populations with excess energy [35-37]. The vacancylike holes in the moiré layer can trap hot electrons and stabilize an optically induced hybrid-layer correlated configuration. The remaining holes may bind with other excitons, leading to the formation of intralayer positive trions, also referred to as attractive polarons. Here, we use the term trion for simplicity. Unlike the steady-state configuration under an electric field [Fig. 1(b)], the optically induced hybrid-layer response reflects a nonequilibrium state characterized by the coexistence of bosonic and fermionic components.

In this Letter, we report electrically induced fractional hybrid-layer generalized Wigner crystals and a filling-selective optically induced hybrid-layer response in $WS_2/MoSe_2/hBN/WSe_2$ heterostructures. First, the $WSe_2$ monolayer probes correlated insulating states at integer and fractional fillings in the moiré layer. Second, we observe interlayer correlated excitonic insulators at both integer and fractional fillings under an applied electric field. Third, we observe that the $WSe_2$ monolayer hosts a filling-selective positive trion response near zero electric field. Additional laser pumping reveals a nonequilibrium hybrid-layer response strongly modulated by the moiré generalized Wigner crystal and Mott insulating states.

The heterostructure is fabricated by vertically stacking a $WSe_2$ monolayer and a $MoSe_2/WS_2$ moiré bilayer separated by a thin hBN spacer. The hBN spacer ($\sim 3.4\ \mathrm{nm}$ for Devices 1 and 2) effectively suppresses interlayer electron-hole recombination and tunneling between the monolayer and moiré layer [38]. Dual-gate configuration independently controls the carrier density ($n$) and out-of-plane electric field ($E$) [Fig. 2(a)]. Optical images of two devices are presented in Fig. S1 [39] (see also Refs. [40-47] therein). Here, three filling factors are defined: the filling factor of the moiré layer $\nu_{\mathrm{m}} = n_{\mathrm{m}}/n_0$, the filling factor of $WSe_2$ monolayer $\nu_{\mathrm{W}} = n_{\mathrm{W}}/n_0$, and the total filling factor $\nu_{\mathrm{t}} = \nu_{\mathrm{W}} + \nu_{\mathrm{m}}$, where $n_{\mathrm{W}}$ and $n_{\mathrm{m}}$ are the carrier densities in the $WSe_2$ monolayer and moiré layer, respectively. $n_0$ is the unit moiré density, corresponding to one carrier per moiré unit cell (Fig. S2 [39]). Figure 2(b) shows the band alignment of the heterostructure. The $MoSe_2/WS_2$ moiré heterobilayer has a type-I band alignment, with both the conduction and valence band edges located in the $MoSe_2$ layer [48,49]. Thus, the $WS_2$ layer provides the moiré potential. The $WSe_2$ and $MoSe_2$ layers exhibit a type-II band alignment.

We first characterize the integer and fractional correlated insulating states in the $MoSe_2/WS_2$ moiré layer at $T = 1.7\ \mathrm{K}$. Under an electric field $E = -85.3\ \mathrm{mV/nm}$ (see Supplemental Material and Fig. S3 for more details [39]), electrons are injected only into the moiré layer, while the $WSe_2$ monolayer remains charge neutral, as indicated by the Fermi level ($E_{\mathrm{F}}$, black dashed line) in Fig. 2(b). Figure 2(c) displays the doping dependence of the second energy derivative of the reflection contrast (original data in Fig. S4 [39]). Two resonances ($M_1$ and $M_2$) centered around 1.614 and 1.648 eV are identified as moiré exciton resonances of $MoSe_2/WS_2$. With electron doping of $MoSe_2$, two new resonances ($M_1^-$ and $M_2^-$) appear around 1.58 and 1.64 eV, corresponding to negative trions located at the moiré potential minima and secondary minima, respectively [16,50,51]. At a higher doping level, an additional peak ($\widetilde{M}_1^-$) appears. Since the oscillator strength of the trion increases linearly with electron doping up to unit moiré density and then decreases [16,51], we assign the gate voltage marked by the black dashed line in Fig. 2(c) to $\nu_{\mathrm{m}} = 1$.

As mentioned above, the $WSe_2$ monolayer remains charge neutral, with the ground state exciton ($A_{1s}$) and the excited Rydberg state ($A_{2s}$) clearly visible [Figs. 2(d) and 2(e)]. At higher doping levels, the positive trion ($A^+$) and negative trions ($A_1^-$ and $A_2^-$) can also be observed [40,52]. Because of the larger Bohr radius of $A_{2s}$ in $WSe_2$ monolayer, this resonance is more sensitive to the overall charge compressibility, making it an effective probe for correlated insulating states [4,6,53] [Fig. 2(a)]. At least five correlated insulating states can be identified [black dashed lines in Fig. 2(e)], including the Mott insulator ($\nu_{\mathrm{m}} =$

1) and generalized Wigner crystal states ($\nu_{\mathrm{m}} = 1/4,\ 1/3,\ 1/2$, and $2/3$), consistent with previous studies [6,41,54].

To probe hybrid-layer correlated states with both layers doped, we fix the top gate voltage ($V_{\mathrm{t}}$) and sweep the bottom gate voltage ($V_{\mathrm{b}}$) [Figs. 3(a)–3(f)]. For $V_{\mathrm{t}} = 4.9\ \mathrm{V}$, the black dashed line in Fig. 3(a) ($V_{\mathrm{b}} = 0.92\ \mathrm{V}$) marks unit moiré filling ($\nu_{\mathrm{m}} = 1$), which corresponds to the intralayer Mott insulator state. The $A_{1s}$ exciton and two negative trion states coexist ($V_{\mathrm{b}} = 0.92\ \mathrm{V}$), indicating that the $WSe_2$ monolayer is electron doped [Fig. 3(b)].

Surprisingly, the trion signals of the $WSe_2$ monolayer are suppressed around $V_{\mathrm{b}} = 0.70\ \mathrm{V}$, while the $A_{2s}$ state exhibits a strong resonance at the same doping level [Fig. 3(c)]. This suggests a hybrid-layer correlated insulating state with electrons distributed across the $WSe_2$ monolayer and the moiré layer at $\nu_{\mathrm{t}} = 1$ [Fig. 3(g)]. At $\nu_{\mathrm{t}} = \nu_{\mathrm{W}} + \nu_{\mathrm{m}} = 1$, the moiré layer is not fully occupied; some sites remain empty and can be treated as vacancylike holes. The electrons at the corresponding positions in the $WSe_2$ monolayer interact with these holes in the moiré layer to form excitons, stabilizing a hybrid-layer Mott insulator at $\nu_{\mathrm{t}} = 1$. This state can be interpreted as a Mott excitonic insulator under a particle-hole transformation, consistent with previously reported interlayer Mott excitonic insulators [left panel of Fig. 3(h)] [41,54-56].

In Figs. 3(c) and 3(f), fractionally filled correlated insulating states are observed at $\nu_{\mathrm{t}} = 1/3$ and $2/3$. Suppressed trion signals in the $WSe_2$ monolayer are detected at the corresponding $V_{\mathrm{b}}$ where these insulating states occur [Figs. 3(b) and 3(e)], similar to the integer filling case. The simultaneous suppression of free carrier trion oscillator strength and the enhancement of the $A_{2s}$ incompressible response suggest that electrons in the $WSe_2$ monolayer interact with holes in the moiré layer, reducing the free carriers’ spectral weight in the $WSe_2$ monolayer, and supporting the formation of fractionally filled hybrid-layer excitonic insulator states [Fig. 3(h)].

We map the integer and fractional hybrid-layer correlated states by integrating the $A_{2s}$ exciton intensity of the $WSe_2$ monolayer [Fig. 3(i)]. Yellow and green mark the correlated insulating states. The red dashed line in Fig. 3(i) separates the charge-neutral and electron-doped regimes of the $WSe_2$ monolayer. In region I, the $WSe_2$ monolayer is charge neutral with no clear trion signal, whereas in region II, it becomes electron doped and shows a trion signal (Fig. S5 [39]). The black dashed lines denote $\nu_{\mathrm{m}} = 1/3,\ 2/3$, and $1$, identified by local trion maxima in $MoSe_2$ (Fig. S5 [39]). When the $WSe_2$ monolayer is charge neutral, the black dashed lines indicate the intralayer generalized

Wigner crystal and Mott insulating states in region I. However, the black dashed lines tilt away in region II, suggesting that maintaining the intralayer generalized Wigner crystal and Mott insulating states requires a higher total electron density. The formation of the hybrid-layer generalized Wigner crystal and Mott insulating states, highlighted by the white dotted circles at $\nu_{\mathrm{t}} = 1/4,\ 1/3,\ 2/3$, and $1$, requires electron filling in both the moiré layer and the $WSe_2$ monolayer [Fig. 3(i)]. When the electron density in $WSe_2$ exceeds the density of available vacancylike holes in the moiré layer, the hybrid-layer correlated insulating state can no longer be maintained, and the $WSe_2$ monolayer exhibits ordinary electron doping. In the presence of charge doping, the $A_{2s}$ exciton also loses oscillator strength due to increased screening.

We then reduce the electric field to $E = 0\ \mathrm{mV/nm}$. For the $1s$ state of the $WSe_2$ monolayer, several discrete features appear below the energy of $A_{1s}$ [Fig. 4(a)]. The $A_{2s}$ response of the $WSe_2$ monolayer associated with the correlated insulating states at fractional and integer fillings remains clearly identifiable [Fig. 4(b)]. Because of their single peak behavior and energies close to $A^+$, these features can be assigned to positive intralayer trions. The electrostatic phase diagram shows the integrated $WSe_2$ positive trion signal [Fig. 4(c)]. The positive trion signal appears just before the correlated insulating states are reached, as indicated by the white dashed lines in Fig. 4(c) extracted from Fig. S6 [39]. Similar results for Device 2 are shown in Fig. S7 [39].

At $E = 0\ \mathrm{mV/nm}$, the $WSe_2$ monolayer is expected to remain charge neutral, while the moiré layer is electron doped [inset of Fig. 4(d)]. There are several possible explanations for the appearance of positive trions in the $WSe_2$ monolayer. The first possible explanation is interlayer tunneling of holes from the $MoSe_2$ layer across the hBN spacer. However, the significant energy mismatch between the valence bands of $WSe_2$ and $MoSe_2$ ($\sim 230\ \mathrm{meV}$) [57,58] strongly suppresses this tunneling process. The second possible explanation is that excitons in the $WSe_2$ monolayer bind with vacancylike holes in the moiré layer to form interlayer trions. When the moiré layer approaches, but has not yet reached, integer or fractional fillings, it can be viewed as a correlated insulator with vacancylike holes. In this configuration, the binding energy of the interlayer trions is expected to differ from that of intralayer trions ($A^+$) and should vary across devices with different hBN spacer thicknesses. However, this is not consistent with our data. In the two measured devices, the energy difference between the emerging signal and the $A_{1s}$ exciton remains identical to that of the $A^+$ trion (Fig. S8 [39]). The third possible explanation is that the holes originate from the light generated hot excitonic or electron-hole populations in $WSe_2$. If the photoinduced electrons are trapped by the vacancylike holes in the moiré layer, the remaining holes can contribute to the formation of positive trions in $WSe_2$. Furthermore, the low optical power and relatively thicker hBN spacer make direct optical injection of interlayer excitons unlikely [44].

To support the third explanation mentioned above, we pump the device with a continuous-wave laser at 633 nm and probe it with broadband white light [Figs. 4(e) and 4(f)]. Compared with the measurements without laser pumping [Fig. 4(a)], the $WSe_2$ positive trion signal is significantly enhanced and extends over a broader doping range with increasing pump power, while remaining strongly suppressed at integer and fractional correlated fillings (Fig. S9 [39]). Empirical calibrations of the positive-trion spectral weight against gate-induced hole density, performed separately at each pump power, yield effective photoinduced hole densities of order $10^{10} - 10^{11}\ \mathrm{cm}^{-2}$ over the measured pump-power range (Fig. S10 [39]). The broad positive trion response therefore reflects a nonequilibrium photoinduced hole population and should not be interpreted as the filling range of a hybrid-layer generalized Wigner crystal or Mott insulator. Pump photon energy dependent measurements further show that this enhancement occurs when the pump efficiently excites $WSe_2$, but not when it mainly excites the $MoSe_2$-related resonance or lies below the intralayer exciton resonances of $WSe_2$, $MoSe_2$, and $WS_2$ (Fig. S11 [39]). In addition, the integer and fractional filling positions show no observable shift under optical pumping (Fig. S12 [39]). These observations, together with the increase in integrated trion intensity with pump power [Fig. 4(d)], indicate that the enhancement arises from additional hot excitonic or electron-hole populations in the monolayer $WSe_2$ by optical excitation, rather than from a change in the moiré filling assignment. The laser enhanced positive trion feature remains observable up to $T = 22\ \mathrm{K}$ (Fig. S13 [39]), indicating an enhanced characteristic temperature scale for the optically induced response.

The schematic in Fig. 4(g) illustrates this process. Under 633 nm excitation, the pump laser generates hot excitonic or electron-hole populations in the $WSe_2$ monolayer and the $MoSe_2/WS_2$ moiré layer [left panel in Fig. 4(g)]. Before full relaxation into the lowest $1s$ exciton manifold, vacancylike holes in the moiré layer provide an additional Coulomb attraction for $WSe_2$ electrons across the hBN spacer, favoring partial charge separation and interlayer electron-hole binding [middle panel in Fig. 4(g)]. The remaining holes in $WSe_2$ then bind with intralayer excitons to form positive trions [right panel in Fig. 4(g)]. Therefore, positive trions can emerge in the nominally charge-neutral regime of $WSe_2$ through a nonequilibrium hybrid-layer response coupled to the underlying Mott insulating and generalized Wigner crystal states of the moiré layer.

Furthermore, the positive trion signal is rapidly quenched under a larger negative electric field (about $-50$ mV/nm), while it becomes more pronounced under a positive electric field [Fig. 4(c)]. This behavior indicates that a negative electric field inhibits the binding of electrons in the $WSe_2$ monolayer with the vacancylike holes in the moiré layer. In contrast, a positive electric field enhances interlayer electron-hole binding, leading to a stronger positive trion signal. The hBN thickness dependence further supports this picture: the positive trion response is strongly suppressed in Device 3 with a 6 nm hBN spacer, consistent with spatial smoothing of the moiré scale electrostatic modulation (Figs. S14 and S15 [39]), whereas a device with a 2.5 nm spacer shows filling selective positive trion features with a characteristic temperature scale comparable to that of the 3.4 nm spacer device (Figs. S16 and S13 [39]). These results support a nonequilibrium hybrid-layer response strongly coupled to the underlying correlated states of the moiré layer, rather than $WSe_2$ defect trapping or hBN-related photodoping.

In summary, our results reveal optical signatures of electrically induced hybrid-layer correlated states at integer and fractional fillings, together with a filling-selective optically induced hybrid-layer response. The electrically induced hybrid-layer generalized Wigner crystals suggest the formation of fractionally filled interlayer excitonic insulator states. The optical response is consistent with interlayer-correlation-assisted charge separation modulated by moiré Mott insulating and generalized Wigner crystal states. At substantially higher photoinduced carrier densities, the same interlayer-correlation-assisted mechanism may provide a route toward stabilizing nonequilibrium hybrid-layer generalized Wigner crystal and Mott insulating states. Moiré superlattices with thin hBN spacers allow control of on-site and interlayer Coulomb interactions to explore complex interlayer correlated states, exciton condensates, superfluidity, and supersolidity [29,59-62].

*Acknowledgments*—E. L. acknowledges support from the National Key R&D Program of China (Grant No. 2024YFA1410500), the Fundamental Research Funds for the Central Universities, the National Natural Science Foundation of China (Grant No. 12374456), the Program for Innovative Talents and Entrepreneur in Jiangsu (Grant No. JSSCTD202408), and the Jiangsu Provincial Department of Science and Technology (Grant No. BK20253040). B. W. acknowledges support from the National R&D Program of China (Grant No. 2022YFA1403601) and the Natural Science Foundation of Jiangsu Province (Grant No. BK20233001). K. W. and T. T. acknowledge support from JSPS KAKENHI (Grants No. 21H05233 and No. 23H02052), CREST (No. JPMJCR24A5), JST, and World Premier International Research Center Initiative (WPI), MEXT, Japan.

Y. G. fabricated the devices. Y. G., Y. J., X. H., and Y. C. performed the experiments. Y. G. and E. L. analyzed the data. B. W. contributed to the theoretical interpretation. T. T. and K. W. provided boron nitride crystals for device fabrication. E. L. supervised the research and coordinated the work. E. L. and Y. G. wrote the manuscript.

*Conflicts of Interest*—The authors declare no competing interests.

*Data availability*—There are no publicly available research data or software supporting this manuscript. Requests for further information or data should be sent to the authors.

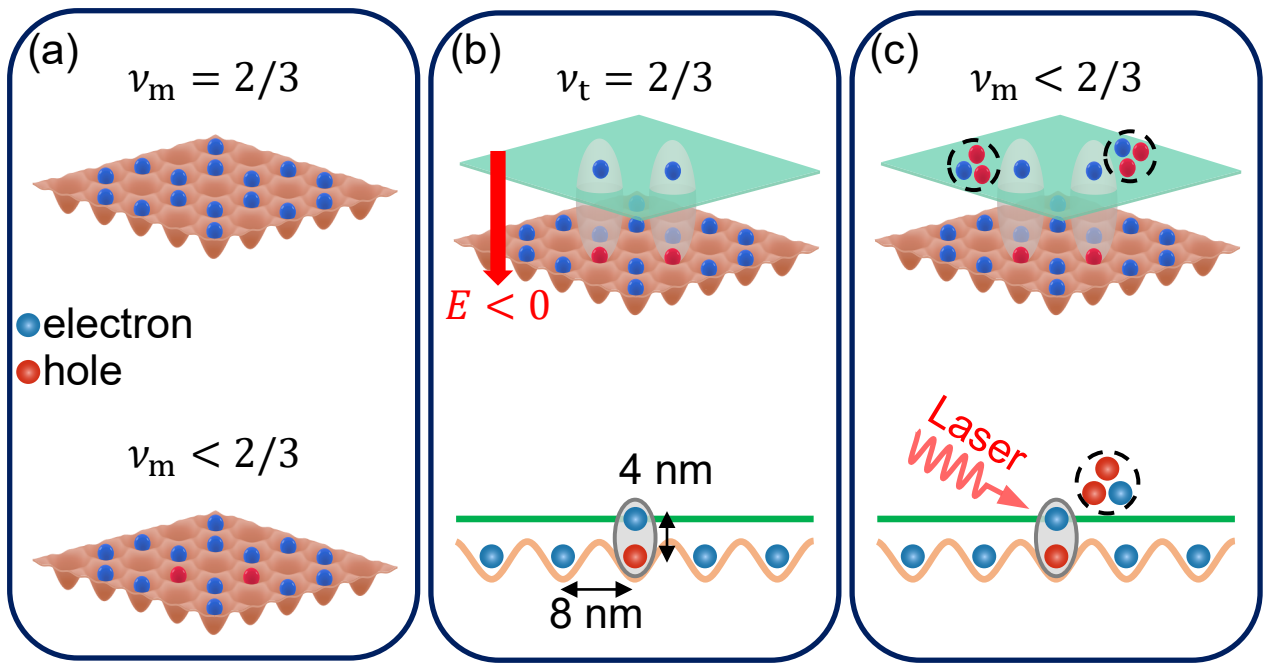

FIG. 1. Hybrid-layer generalized Wigner crystal. (a) Schematic illustration of a generalized Wigner crystal in a moiré superlattice with filling factor $\nu_{\mathrm{m}} = 2/3$. When $\nu_{\mathrm{m}} < 2/3$, the unoccupied moiré sites can be regarded as vacancylike holes from the perspective of the generalized Wigner crystal. Blue and red spheres represent electrons and holes, respectively. (b) Schematic illustration of an electrically induced hybrid-layer generalized Wigner crystal. The upper green layer represents the monolayer, and the lower orange layer represents the moiré layer. (c) Schematic illustration of a possible optically induced hybrid-layer generalized Wigner crystal at sufficiently high photoinduced carrier density.

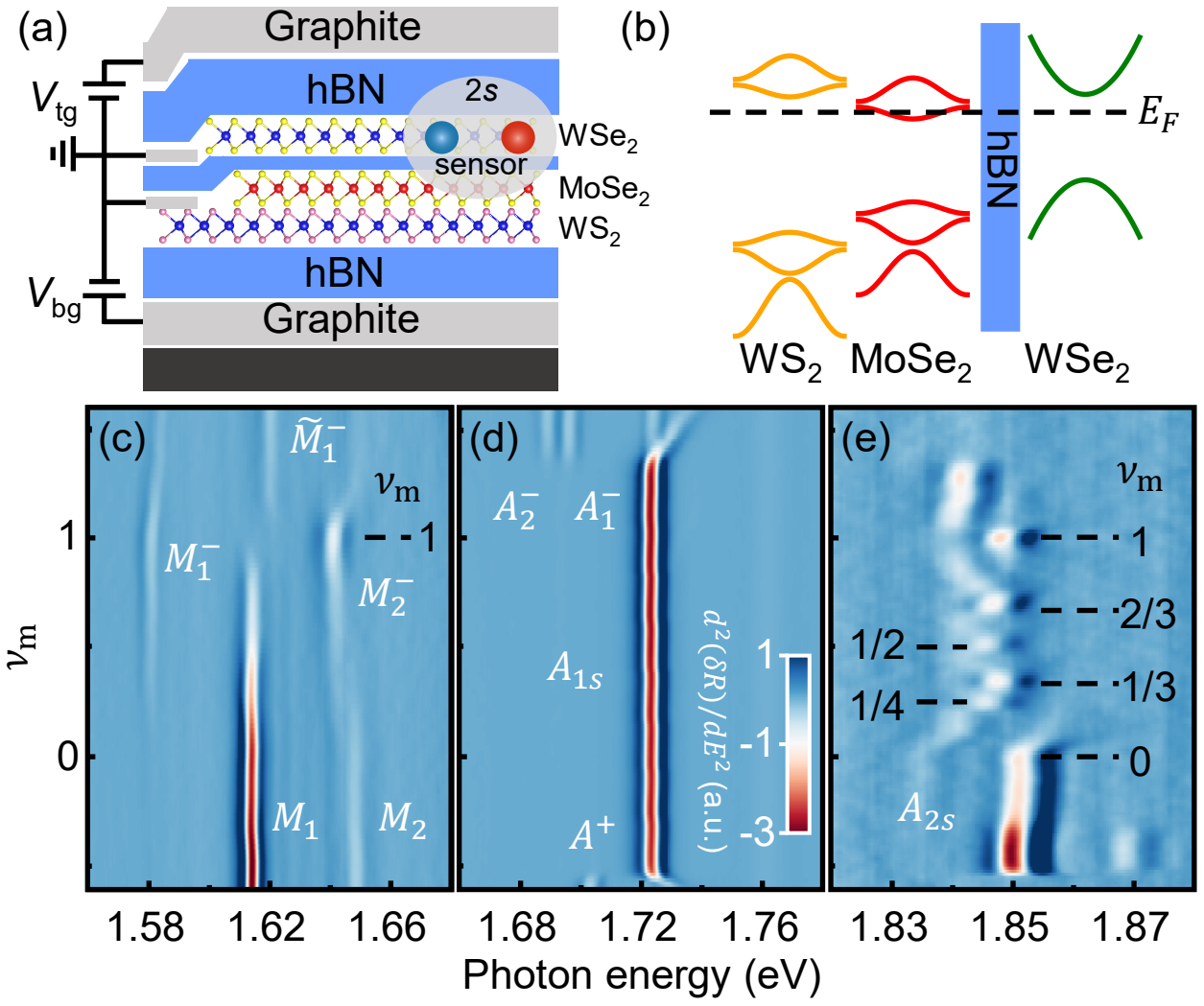

FIG. 2. Intralayer generalized Wigner crystals in the moiré layer. (a) Schematic illustration of the double-layer heterostructure composed of a $MoSe_2/WS_2$ moiré layer and a $WSe_2$ monolayer. Top ($V_{tg}$) and bottom ($V_{bg}$) gate voltages are used to independently tune the gate-induced carrier density ($n'$) and the out-of-plane electric field ($E$). (b) Band alignment of the heterostructure. (c)–(e) Doping dependence of the second energy derivative of the reflection contrast $d^2(\delta R)/dE^2$ at $E = -85.3 \text{ mV/nm}$, corresponding to the $MoSe_2$ moiré excitons (c), the $WSe_2$ $A_{1s}$ exciton (d), and the $WSe_2$ $A_{2s}$ exciton (e), respectively.

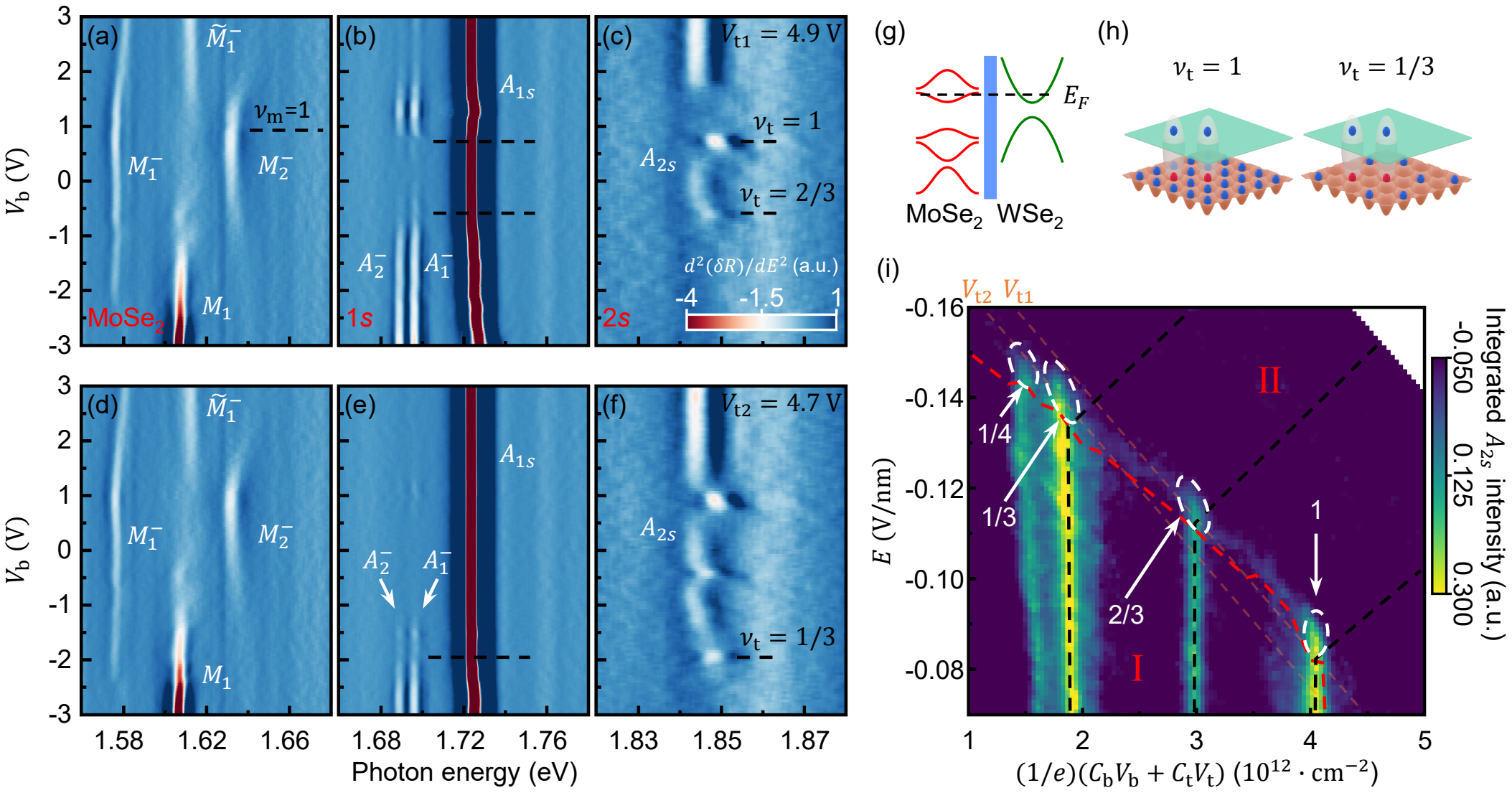

FIG. 3. Electrically induced hybrid-layer generalized Wigner crystals. (a)–(f) Gate dependent $d^2(\delta R)/dE^2$ spectra at different top gate voltages, $V_t = 4.9$ V (a)–(c), and $V_t = 4.7$ V (d)–(f). The spectra correspond to three distinct photon energy ranges, highlighting the $MoSe_2$ moiré excitons [(a),(d)], the $WSe_2$ $A_{1s}$ exciton [(b),(e)], and the $WSe_2$ $A_{2s}$ exciton [(c),(f)]. (g) Schematic of the corresponding band alignment and Fermi level. (h) Schematic illustration of integer and fractional correlated excitonic insulator states, relative to the Mott insulator and generalized Wigner crystals. (i) Electrostatic phase diagram as a function of $(1/e)(C_bV_b + C_tV_t)$ and the $E$ field, obtained by integrating the intensity of the $WSe_2$ $A_{2s}$ exciton over 1.845–1.851 eV. The red dashed line separates regions with and without the $WSe_2$ intralayer trion signal. The black dashed lines mark the intralayer generalized Wigner crystal and Mott insulating states of the moiré bilayer ($\nu_m = 1/3$, $\nu_m = 2/3$ and $\nu_m = 1$). Hybrid-layer Mott insulating and generalized Wigner crystal states are highlighted by the white dotted circles.

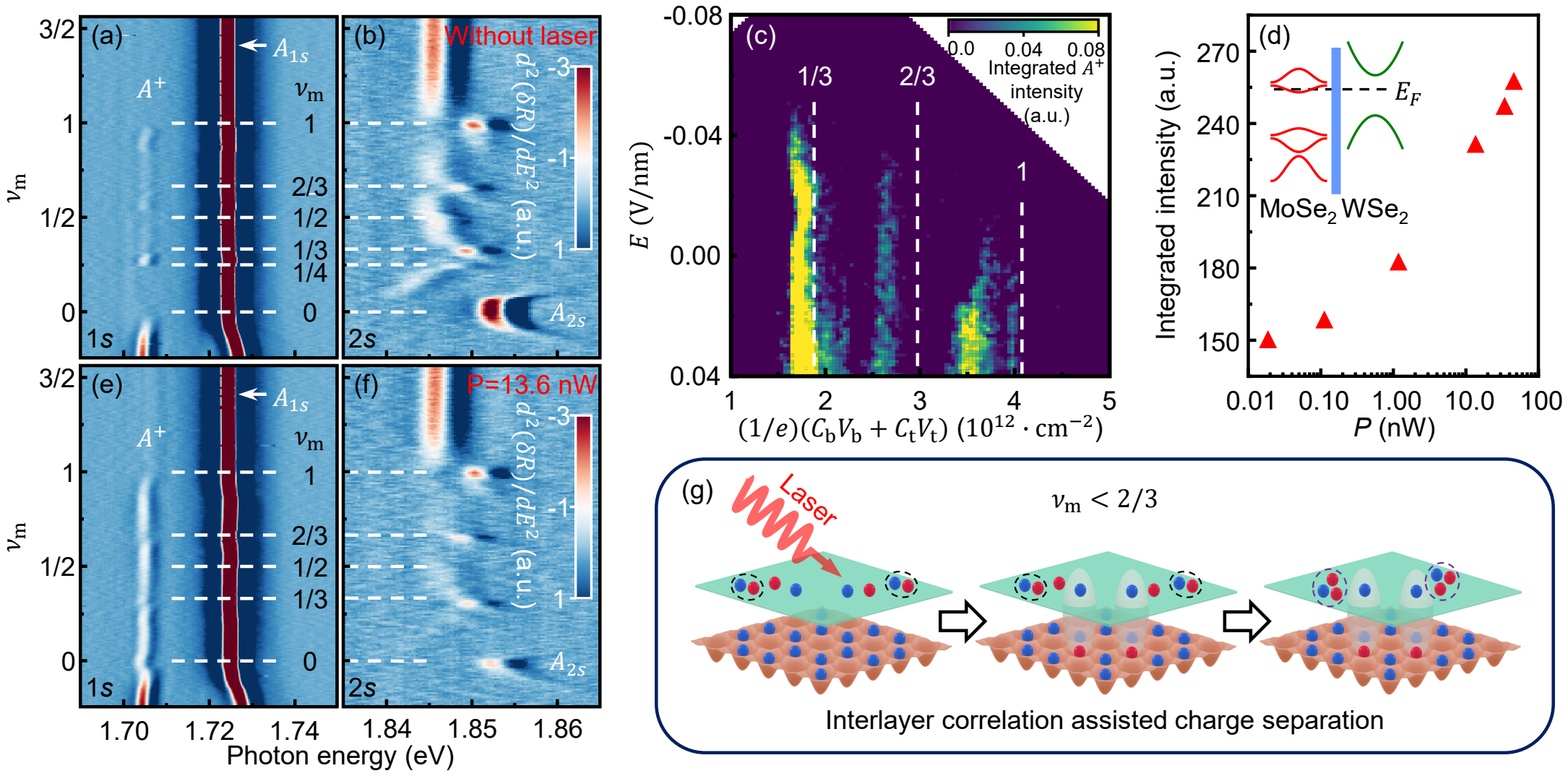

FIG. 4. Filling-selective optically induced hybrid-layer response. (a),(b) Gate dependent $d^2(\delta R)/dE^2$ spectra of the $WSe_2$ 1*s* (a) and 2*s* (b) excitons without additional laser pumping. (c) Electrostatic phase diagram of the positive trion response as a function of $(1/e)(C_\text{b}V_\text{b} + C_\text{t}V_\text{t})$ and the $E$ field, obtained by integrating the intensity of the $WSe_2$ positive trion ($A^+$) resonance over 1.702–1.705 eV. The white dashed lines, from left to right, correspond to correlated insulating states at $\nu_\text{m} = 1/3$, $2/3$, and $1$. (d) Laser power dependence of the integrated $A^+$ intensity obtained by integrating the reflection contrast over the corresponding energy and voltage range. The inset shows the band alignment and Fermi level corresponding to (a). (e),(f) Gate dependent $d^2(\delta R)/dE^2$ spectra of $WSe_2$ 1*s* (e) and 2*s* (f) excitons under additional 633 nm laser pumping with a power of 13.6 nW. (g) Schematic illustration of the interlayer correlation assisted charge separation process at $\nu_\text{m} < 2/3$, where photoinduced hot electrons are stabilized by vacancylike holes in the moiré layer.

# Supplementary Material of

# Electrically and optically induced fractional hybrid-layer generalized Wigner crystals in moiré heterostructures

Yuanlong Guo[1], Yongkang Jian[1], Xiangzhi Hong[1], Yang Chen[1], Takashi Taniguchi[2], Kenji Watanabe[3], Baigeng Wang[1], Erfu Liu[1*]

[1]School of Physics, National Laboratory of Solid State Microstructures, and Collaborative Innovation Center for Advanced Microstructures, Nanjing University, Nanjing, China.

[2]Research Center for Materials Nanoarchitectonics, National Institute for Materials Science, 1-1 Namiki, Tsukuba 305-0044, Japan.

[3]Research Center for Electronic and Optical Materials, National Institute for Materials Science, 1-1 Namiki, Tsukuba 305-0044, Japan.

[*]Corresponding author. Email: erfuliu@nju.edu.cn

## Table of contents

# 1. Device fabrication

We fabricate hBN-encapsulated dual-gate devices consisting of a $WSe_2$ monolayer and a $MoSe_2/WS_2$ moiré bilayer, separated by a thin hBN spacer (~ 3 nm). Bulk crystals of $WSe_2$, $WS_2$, and $MoSe_2$ are from HQ Graphene. We first exfoliate $WSe_2$, $MoSe_2$, $WS_2$ monolayers, multilayer graphene, and thin hBN flakes onto $Si/SiO_2$ substrates. These thin flakes are then assembled using a polycarbonate (PC) based dry-transfer technique. Electron beam lithography and electron beam evaporation are used to pattern and deposit gold contacts (~ 50 nm). Monolayers of $MoSe_2$ and $WS_2$ are selected with sharp crystal edges forming either 60° or 120° angles. These edges are aligned during the stacking process to achieve a relative twist angle close to 0° or 60° for the moiré layer. To suppress interlayer tunneling, $MoSe_2$ and $WSe_2$ are intentionally misaligned to create a large momentum mismatch. The thickness of hBN layers is measured by atomic force microscopy. For Device 1 and Device 2, the hBN spacer is around 3.4 nm. Device 3 has a thicker hBN spacer of approximately 6 nm. To examine the thinner-spacer limit, we also measured Device 4 with an hBN spacer of approximately 2.5 nm. Figure S1 presents the optical images of Device 1 and Device 2.

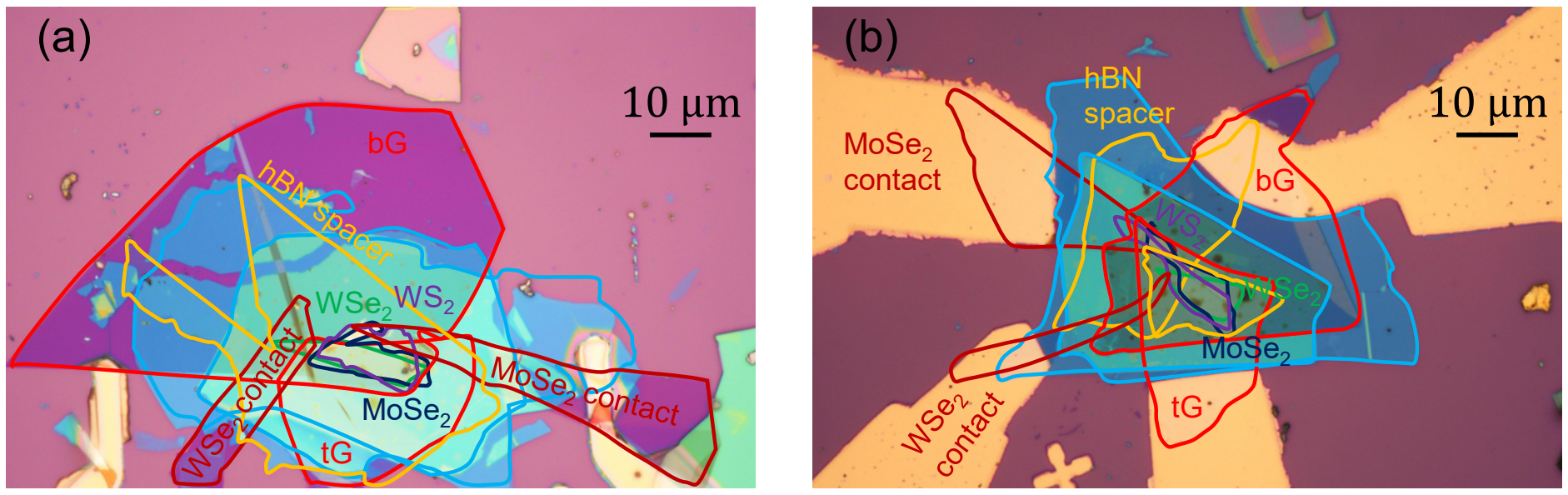

Fig. S1. Optical image of Device 1 (a) and Device 2 (b). All layers are represented by different colors. tG and bG represent the top and bottom gate, respectively.

## 2. Calculation of the moiré density

In Fig. S2, we estimate the moiré superlattice density using quantum oscillations of the Landau levels [S1]. At hole doping, the average gate voltage spacing between adjacent oscillation peaks is ~ 0.18 V. We use the Landau level (LL) degeneracy $N_{\mathrm{LL}} = eB/2\pi\hbar$, excluding spin and valley degeneracy. This gives a charge carrier density ($\Delta n$) of the average voltage spacing between adjacent amplitude peaks as $\Delta n = N_{\mathrm{LL}} = 2.18 \times 10^{11}\ \mathrm{cm}^{-2}$. The change in gate voltage corresponding to the range from $\nu_{\mathrm{m}} = 0$ to $\nu_{\mathrm{m}} = 1$ is $\Delta V = 2.72\ \mathrm{V} - 0.52\ \mathrm{V} = 2.20\ \mathrm{V}$, yielding a moiré density $n_0 = 2.7 \times 10^{12}\ \mathrm{cm}^{-2}$. We also estimate the moiré density using the measured hBN thickness by AFM. Assuming a constant device capacitance $C = \varepsilon_{\mathrm{hBN}}\varepsilon_0(1/d_{\mathrm{b}} + 1/d_{\mathrm{t}})$ for Device 1, and using the same gate voltage $\Delta V = 2.20\ \mathrm{V}$, we obtain a moiré density of $n_0 = 3.56 \times 10^{12}\ \mathrm{cm}^{-2}$. These two methods provide comparable estimates of the moiré density.

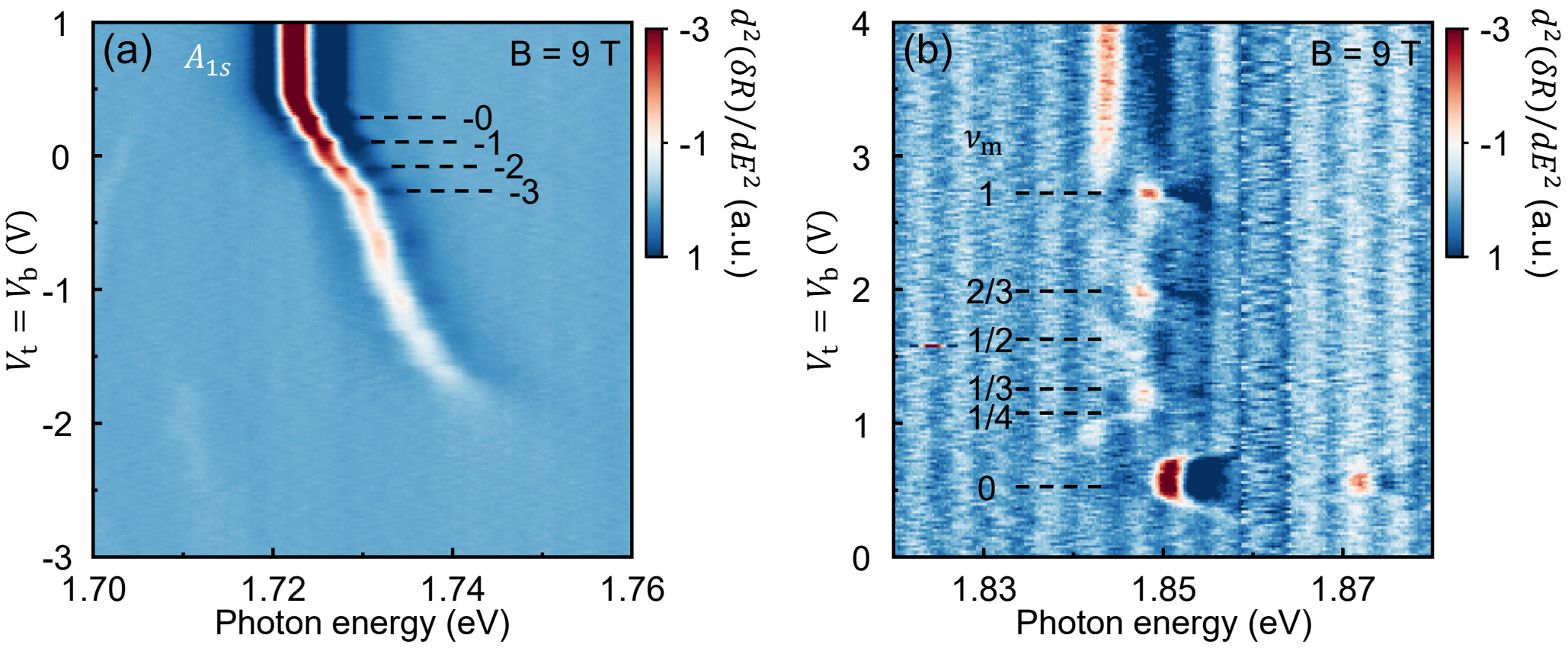

Fig. S2. (a) Gate dependent $d^2(\delta R)/dE^2$ of the $WSe_2$ monolayer ground state exciton ($A_{1s}$) in left-handed circular polarization for Device 1, corresponding to optical transitions in the *K* valley, measured under a magnetic field of $B = 9.0\ \mathrm{T}$. The black dashed lines indicate quantum oscillations of the $A_{1s}$ exciton under hole doping. (b) Similar measurements for the 2*s* exciton ($A_{2s}$) are shown. The black dashed lines indicate the integer and fractional filled correlated states. The moiré density is calculated by using quantum oscillations or device geometry capacitance.

## 3. Calculation of the electric field

Considering that the $WSe_2$ monolayer and the $MoSe_2/WS_2$ moiré layer have different geometric capacitance to the top and bottom gates, we analyze the limiting case at low doping, where electrons are mainly injected into the $MoSe_2/WS_2$ moiré layer while the $WSe_2$ monolayer remains charge neutral. The capacitance can be calculated as [S2]:

$$C_{\mathrm{b}} = \frac{\varepsilon_0}{\frac{d_{\mathrm{b}}}{\varepsilon_{\mathrm{hBN}}}}, \quad C_{\mathrm{t}} = \frac{\varepsilon_0}{\frac{d_{\mathrm{t}}}{\varepsilon_{\mathrm{hBN}}} + \frac{d_{\mathrm{m}}}{\varepsilon_{\mathrm{hBN}}} + \frac{d_{\mathrm{WSe_2}}}{\varepsilon_{\mathrm{WSe_2}}}} \tag{1}$$

The dual-gate configuration allows for independent tuning of both the gate-induced electron density ($n'$)

$$n' = \frac{1}{e}\left[C_{\mathrm{b}}V_{\mathrm{b}} + C_{\mathrm{t}}V_{\mathrm{t}}\right] = \frac{1}{e}\left[\frac{\varepsilon_0}{\frac{d_{\mathrm{b}}}{\varepsilon_{\mathrm{hBN}}}}V_{\mathrm{b}} + \frac{\varepsilon_0}{\frac{d_{\mathrm{t}}}{\varepsilon_{\mathrm{hBN}}} + \frac{d_{\mathrm{m}}}{\varepsilon_{\mathrm{hBN}}} + \frac{d_{\mathrm{WSe_2}}}{\varepsilon_{\mathrm{WSe_2}}}}V_{\mathrm{t}}\right] \tag{2}$$

and out-of-plane electric field ($E$)

$$E = \frac{1}{2}\left(\frac{1}{d_{\mathrm{b}}}V_{\mathrm{b}} - \frac{1}{d_{\mathrm{t}}+d_{\mathrm{m}}+d_{\mathrm{WSe_2}}}V_{\mathrm{t}}\right) \tag{3}$$

where $d_{\mathrm{t}}$, $d_{\mathrm{m}}$, $d_{\mathrm{WSe_2}}$ and $d_{\mathrm{b}}$ are the thicknesses of the top hBN, middle hBN spacer, $WSe_2$ monolayer, and bottom hBN layer, respectively. $\varepsilon_0$ is the vacuum permittivity, $\varepsilon_{\mathrm{WSe_2}} = 6.2$ is the dielectric constant of $WSe_2$, and $\varepsilon_{\mathrm{hBN}} = 3.1$ is the dielectric constant of hBN. In Fig. 2(c-e), the out-of-plane electric field is calculated to be $E = -85.3\ \mathrm{mV/nm}$, with $d_{\mathrm{b}} = 18.3\ \mathrm{nm}$, $d_{\mathrm{t}} = 16.4\ \mathrm{nm}$, $d_{\mathrm{m}} = 3.4\ \mathrm{nm}$, $d_{\mathrm{WSe_2}} = 0.65\ \mathrm{nm}$ for Device 2. In Figs. 3(i) and 4(c), the out-of-plane electric field for Device 1 is calculated with $d_{\mathrm{b}} = 21.9\ \mathrm{nm}$, $d_{\mathrm{t}} = 20.5\ \mathrm{nm}$, $d_{\mathrm{m}} = 3.4\ \mathrm{nm}$.

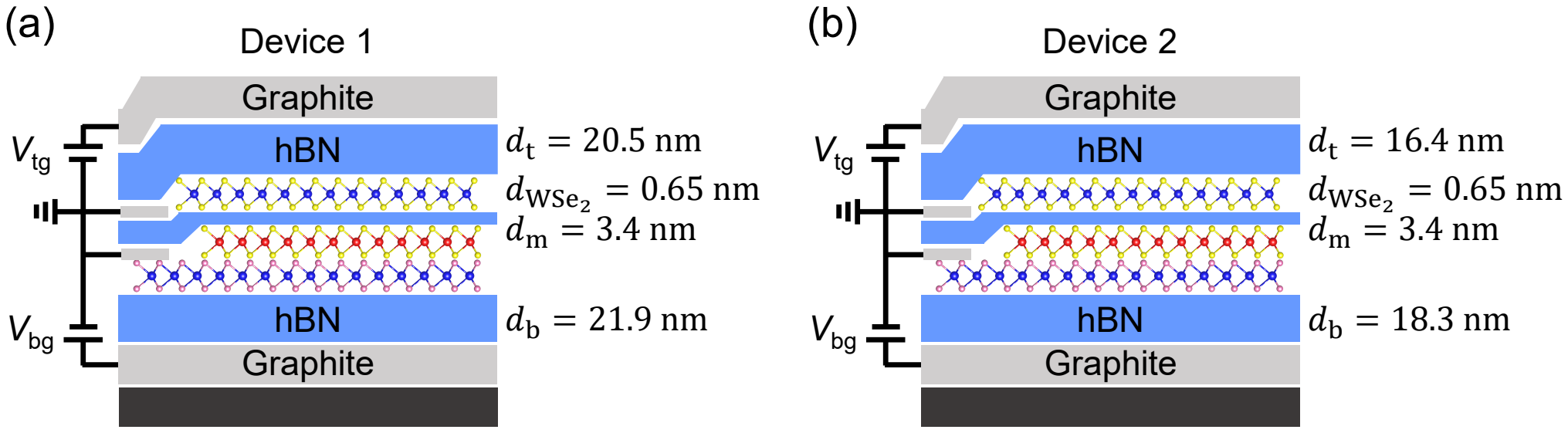

Fig. S3. Schematic illustrations of the double-layer heterostructures for Device 1 (a) and Device 2 (b). The thickness of the hBN layers and the $WSe_2$ monolayer used in the calculations are indicated.

## 4. Optical measurements

Reflection contrast measurements are performed in a closed-cycle cryostat (attoDRY 2100e) with a base temperature down to 1.6 K and magnetic fields up to 9 T. A broadband white light source (Thorlabs SLS302) coupled into a single-mode fiber is focused onto the devices through an objective lens with a numerical aperture (NA) of 0.82, resulting in a spot size of about $1\ \mu\mathrm{m}$. The reflected light is collected by the same objective and analyzed by a spectrometer (Princeton Instruments IsoPlane320) with a charge-coupled device (CCD, Princeton Instruments BLAZE-400HRX). To obtain the reflection contrast spectrum, three reflection spectra are measured: the reflection from the sample region ($R_\mathrm{s}$), the reflection at a high gate voltage $V_\mathrm{b} = V_\mathrm{t} = -4.32\ \mathrm{V}$ on the sample region ($R_\mathrm{v}$), and the reflection from a nearby area without TMD layers ($R_\mathrm{r}$). The reflection contrast is calculated as $\delta R = \Delta R/R = (R_\mathrm{s} - R_\mathrm{r})/R_\mathrm{r}$ or $\delta R = \Delta R/R = (R_\mathrm{s} - R_\mathrm{v})/R_\mathrm{v}$, depending on the reference used. A 650 nm long-pass filter and an 850 nm short-pass filter are used to isolate the relevant spectral range. To enhance the spectral features, the second-order derivative of the reflection contrast with respect to photon energy $d^2(\delta R)/dE^2$ is taken. The original reflection contrast data of Fig. 2(c-e) are presented in Fig. S4.

Laser pumped reflection measurements are performed by adding a 633 nm continuous-wave laser source (Thorlabs HNL210L) as a pump to generate hot excitonic/electron-hole populations under nonresonant excitation. Both the pump and probe beams are focused onto the same device location. The probe white light power is kept at approximately 6 nW, while the pump power is varied as indicated in the corresponding measurements. To quantify the trion signal shown in Fig. 4(d), we first define a background region in the energy range of 1.689–1.692 eV and the voltage range of 0.43–2.75 V, where no positive trion signal is expected. The background intensity $\sum R_\mathrm{b}$ at each pump power is obtained by summing the reflection contrast $\delta R$ over this region. The intralayer trion signal $\sum R_\mathrm{t}$ is then extracted by summing $\delta R$ over the energy range of 1.702 – 1.705 eV and the same voltage range. The net trion signal at each pump power is calculated as $\sum R_\mathrm{t} - \sum R_\mathrm{b}$.

Measurements with different pump photon energies are performed using 633 nm, 660 nm, 752 nm, and 810 nm continuous-wave excitation. These measurements are used to identify whether the positive-trion response originates from $WSe_2$-related hot excitonic/electron-hole populations, $MoSe_2$ excitation, possible interlayer excitation, or nonspecific photodoping effects.

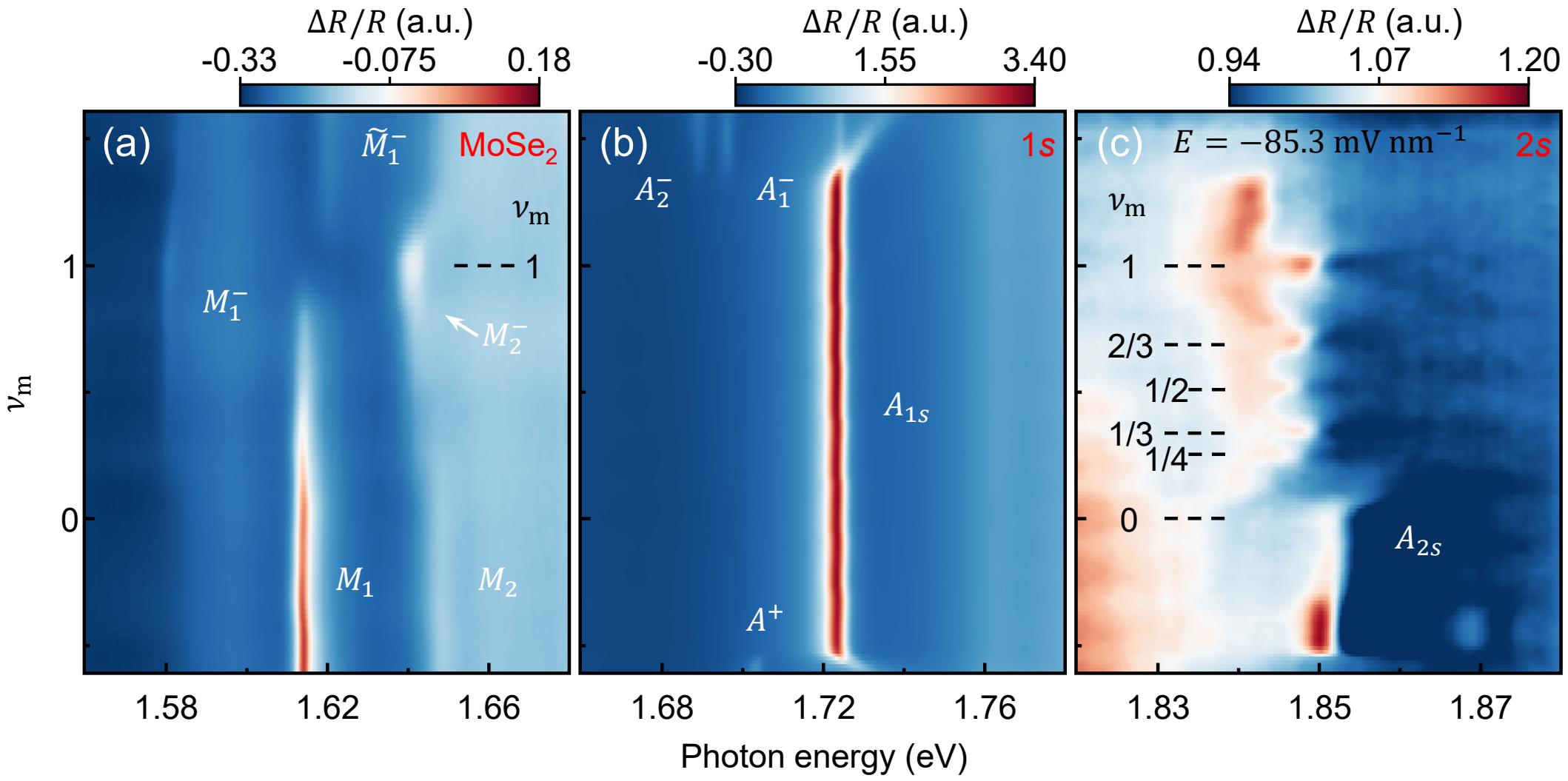

Fig. S4. (a-c) Doping dependence of the reflection contrast $\delta R$ in three distinct photon energy ranges, corresponding to the moiré excitons of $MoSe_2$ (a), the 1*s* exciton (b), and the 2*s* exciton (c) of the $WSe_2$ monolayer, respectively. The moiré excitons ($M_1$ and $M_2$) and negative trions ($M_1^-$, $M_2^-$ and $\tilde{M}_1^-$) of the $MoSe_2/WS_2$ moiré layer in (a), the ground state exciton ($A_{1s}$), positive trion ($A^+$) and negative trions ($A_1^-$ and $A_2^-$) of the $WSe_2$ monolayer in (b), and the excited Rydberg state ($A_{2s}$) in (c), are labeled.

## 5. $WSe_2$ electron doping boundary and intralayer correlated states

To determine the $WSe_2$ electron doping boundary and the intralayer correlated states in the $MoSe_2/WS_2$ moiré layer in Fig. 3(i), we integrate $d^2(\delta R)/dE^2$ over the energy ranges corresponding to the $WSe_2$ negative trions and the $MoSe_2$ negative trion ($M_1^-$), respectively. The red dashed line in Fig. S5(a) indicates the boundary separating the charge-neutral region (I) from the electron-doped region (II), determined using an integrated $WSe_2$ negative trion intensity threshold around 0.011. The black dashed lines in Fig. S5(b) mark the local maxima of the $MoSe_2$ trion signal, corresponding to the intralayer generalized Wigner crystal and Mott insulating states at filling factors $\nu_{\mathrm{m}} = 1/3, 2/3, \text{and } 1$. The reflection spectra of the $WSe_2$ negative trions at two representative points along the boundary are presented in Fig. S5(d), where clear negative trion signals are still visible. We also tested a slightly lower threshold intensity of approximately 0.005 for the $WSe_2$ negative trion response [Fig. S5(c)]. This criterion extends the electron-doped region further along the positive electric field direction, indicating that the small apparent tip region in Fig. 3(i) is partly related to the threshold used to define the $WSe_2$ electron doping boundary.

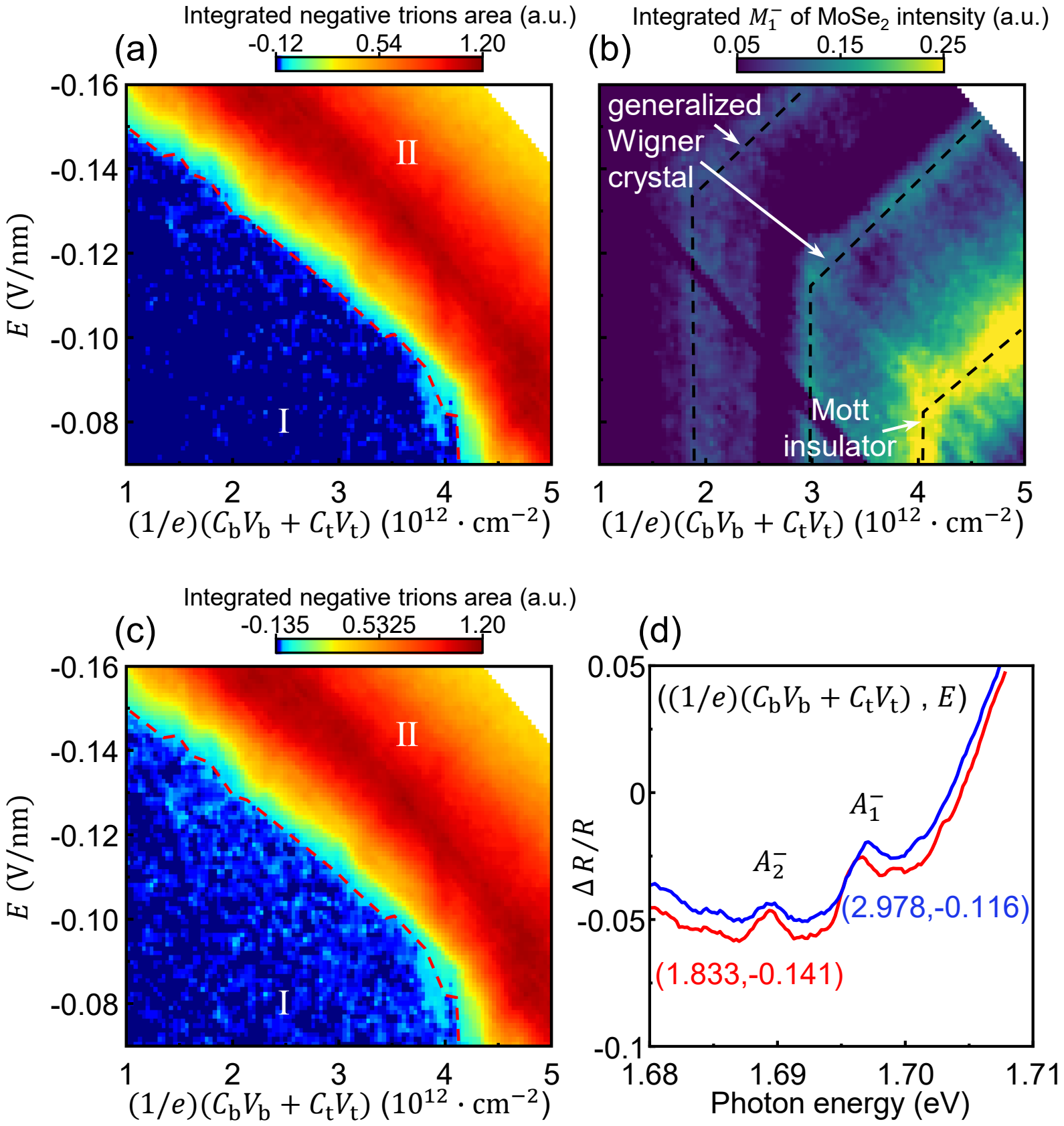

Fig. S5. (a) Electrostatic phase diagram of electron doping in the $WSe_2$ monolayer as a function of $(1/e)(C_{\mathrm{b}}V_{\mathrm{b}} + C_{\mathrm{t}}V_{\mathrm{t}})$ and the $E$ field, obtained by integrating $d^2(\delta R)/dE^2$ over the energy range corresponding to the $WSe_2$ negative trions ($A_1^-$ and $A_2^-$, 1.688–1.699 eV). The boundary is determined using an intensity threshold around 0.011. (b) Electrostatic phase diagram of the intralayer generalized Wigner crystal and Mott insulating states as a function of $(1/e)(C_{\mathrm{b}}V_{\mathrm{b}} + C_{\mathrm{t}}V_{\mathrm{t}})$ and the $E$ field, obtained by integrating $d^2(\delta R)/dE^2$ over the $MoSe_2$ negative trion ($M_1^-$) in the energy range of (1.575–1.579 eV). The black dashed lines mark $\nu_{\mathrm{m}} = 1/3, 2/3, \text{and } 1$. (c) Electrostatic phase diagram of $WSe_2$ electron doping, obtained by integrating the $WSe_2$ negative-trion response. The boundary is determined using a slightly lower threshold intensity to illustrate the extent of the $WSe_2$ electron-doped regime. (d) Reflection spectra of the $WSe_2$ negative trions at two representative points on the boundary between region I and II.

## 6. Determination of correlated insulating states from the $WSe_2$ $A_{2s}$ response

To identify the correlated insulating states at integer and fractional fillings shown by the white dashed lines in Fig. 4(c), we integrate $d^2(\delta R)/dE^2$ over the energy range corresponding to the $WSe_2$ $A_{2s}$ exciton (1.845–1.851 eV). The black dashed lines in Fig. S6, from left to right, correspond to the correlated insulating states at $\nu_{\mathrm{m}} = 1/3$, $2/3$, and $1$, respectively. By comparing this phase diagram with the electrostatic phase diagram obtained from the integrated $WSe_2$ positive trion signal, we find that the positive trion feature emerges immediately before the corresponding correlated insulating states are reached.

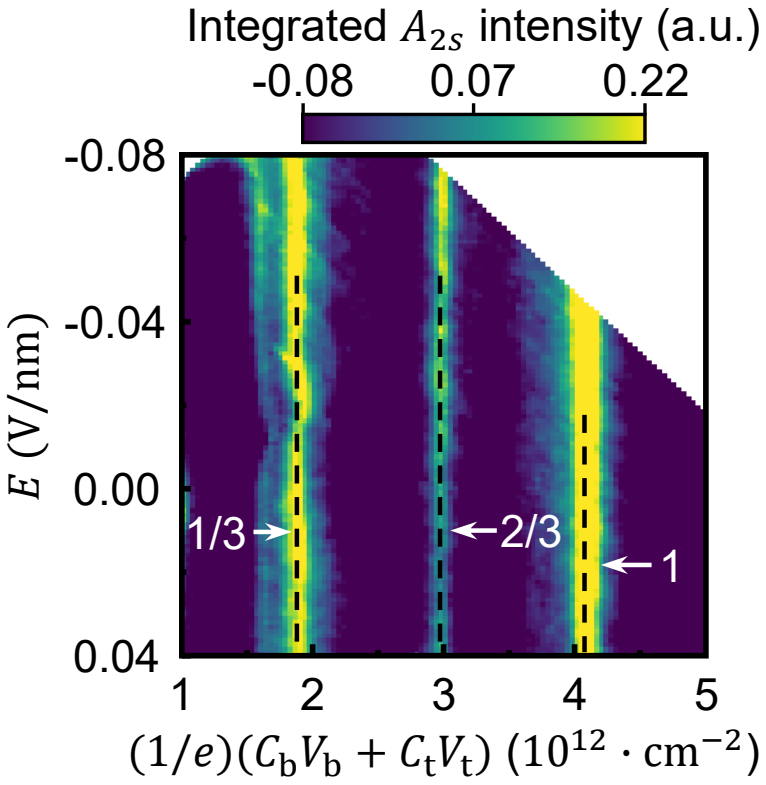

Fig. S6. Electrostatic phase diagram of the correlated insulating states as a function of $(1/e)(C_{\mathrm{b}}V_{\mathrm{b}} + C_{\mathrm{t}}V_{\mathrm{t}})$ and the $E$ field, obtained by integrating $d^2(\delta R)/dE^2$ over the $WSe_2$ $A_{2s}$ exciton resonance (1.845–1.851 eV). The black dashed lines from left to right correspond to the correlated insulating states at $\nu_{\mathrm{m}} = 1/3$, $2/3$, and $1$.

## 7. Optically induced hybrid-layer correlated response for Device 2

In Device 2, a similar filling-selective optically induced hybrid-layer response is also observed at $E = 0$ mV/nm. For the $A_{1s}$ exciton of the $WSe_2$ monolayer, several discrete positive intralayer trion features appear below the $A_{1s}$ energy [Fig. S7(a)]. These positive trions emerge immediately before the electron filling reaches the correlated insulating states at both fractional and integer fillings [white dashed lines in Fig. S7(a)].

We further perform measurements on Device 2 under 633 nm continuous-wave laser excitation with a power of approximately 22.8 nW, while probing with broadband white light [Fig. S7(c), (d)]. Compared with the case without laser pumping [Fig. S7(a)], the positive trion signal in the $WSe_2$ monolayer is significantly enhanced under laser pumping. Moreover, the trion signal extends over a broad doping range but remains strongly suppressed at both integer and fractional correlated fillings.

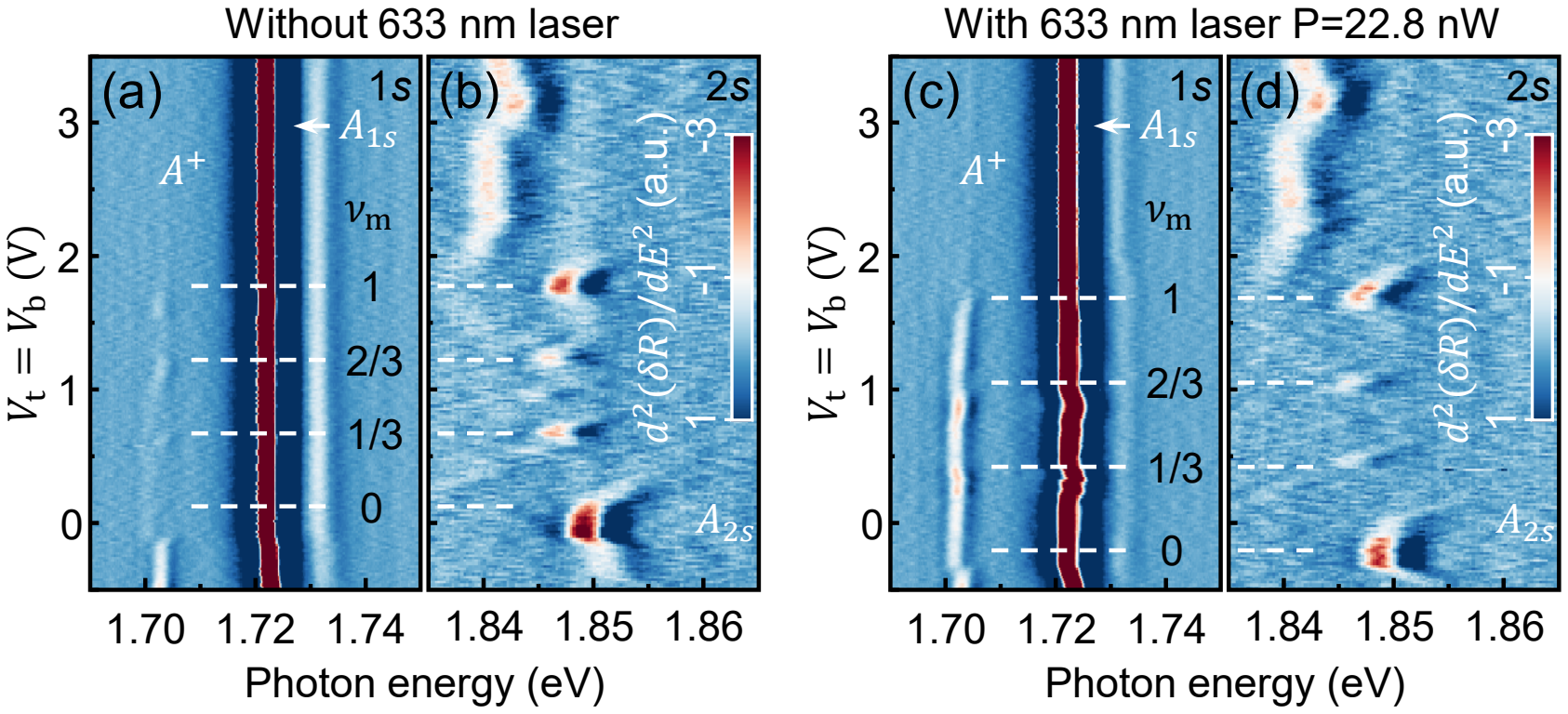

Fig. S7. (a-b) Gate dependent $d^2(\delta R)/dE^2$ spectra of the 1*s* (a) and 2*s* (b) excitons of the $WSe_2$ monolayer in Device 2 without 633 nm laser pumping. The white dashed lines indicate the integer and fractional correlated fillings in the moiré layer. (c-d) Gate dependent $d^2(\delta R)/dE^2$ spectra of the 1*s* (c) and 2*s* (d) excitons under 22.8 nW laser pumping at 633 nm.

## 8. Energy comparison between the discrete features and the $WSe_2$ positive trion

To determine whether the discrete features below the $A_{1s}$ energy correspond to $WSe_2$ intralayer positive trions rather than interlayer trions, we analyze the gate dependent energy difference $\Delta E = E_{\text{discrete}} - E_{A^+}$ between these discrete features and the reference $WSe_2$ positive trion ($A^+$) across different devices and pump powers [Fig. S8]. For both measured devices, the energies of the discrete features are consistent with that of the $WSe_2$ intralayer positive trion. This result indicates that the emerging discrete features have the same energy as the $WSe_2$ $A^+$ trion, confirming their intralayer origin.

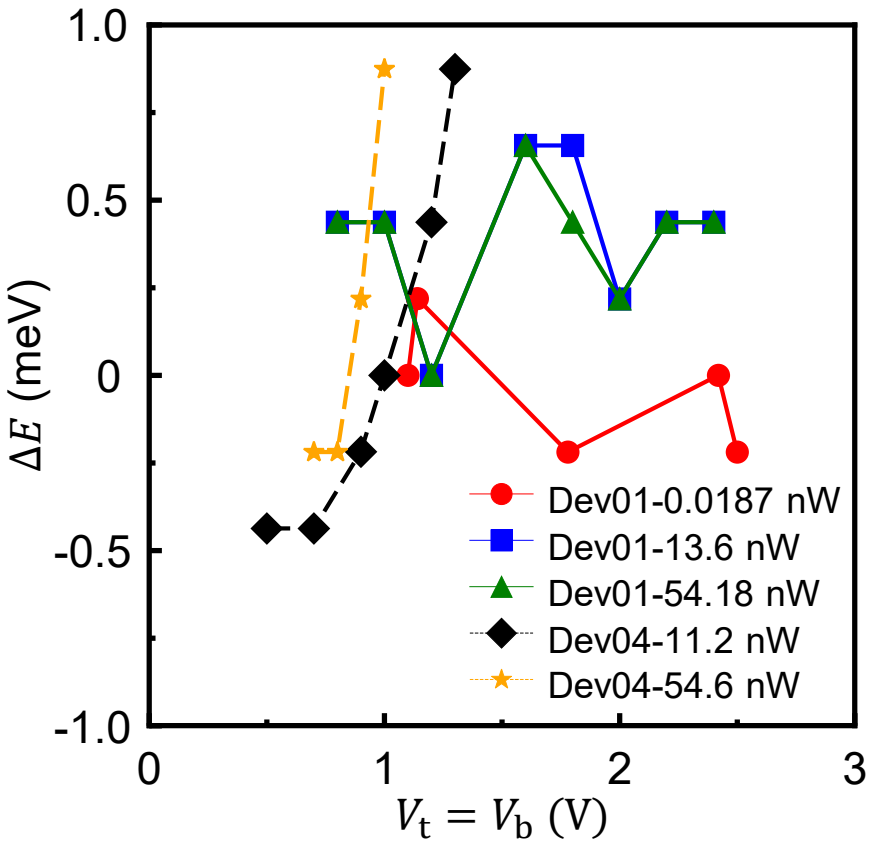

Fig. S8. Gate dependent energy difference $\Delta E = E_{\text{discrete}} - E_{A^+}$ between the discrete features and the reference $WSe_2$ positive trion ($A^+$) across different devices and pump powers.

## 9. Laser power dependence of the hybrid-layer correlated response

To interpret the photoinduced hole population in $WSe_2$, we consider a scenario in which partial charge separation of the light-generated hot excitonic/electron-hole population is assisted by vacancy-like holes in the moiré layer. In this scenario, photoinduced electrons are stabilized through interlayer Coulomb interaction, while the remaining holes contribute to the formation of positive trions. To test this picture, we pump the device with a continuous-wave laser and probe it with broadband white light while varying the excitation power. Figure S9 presents the corresponding results over an extended pump power range.

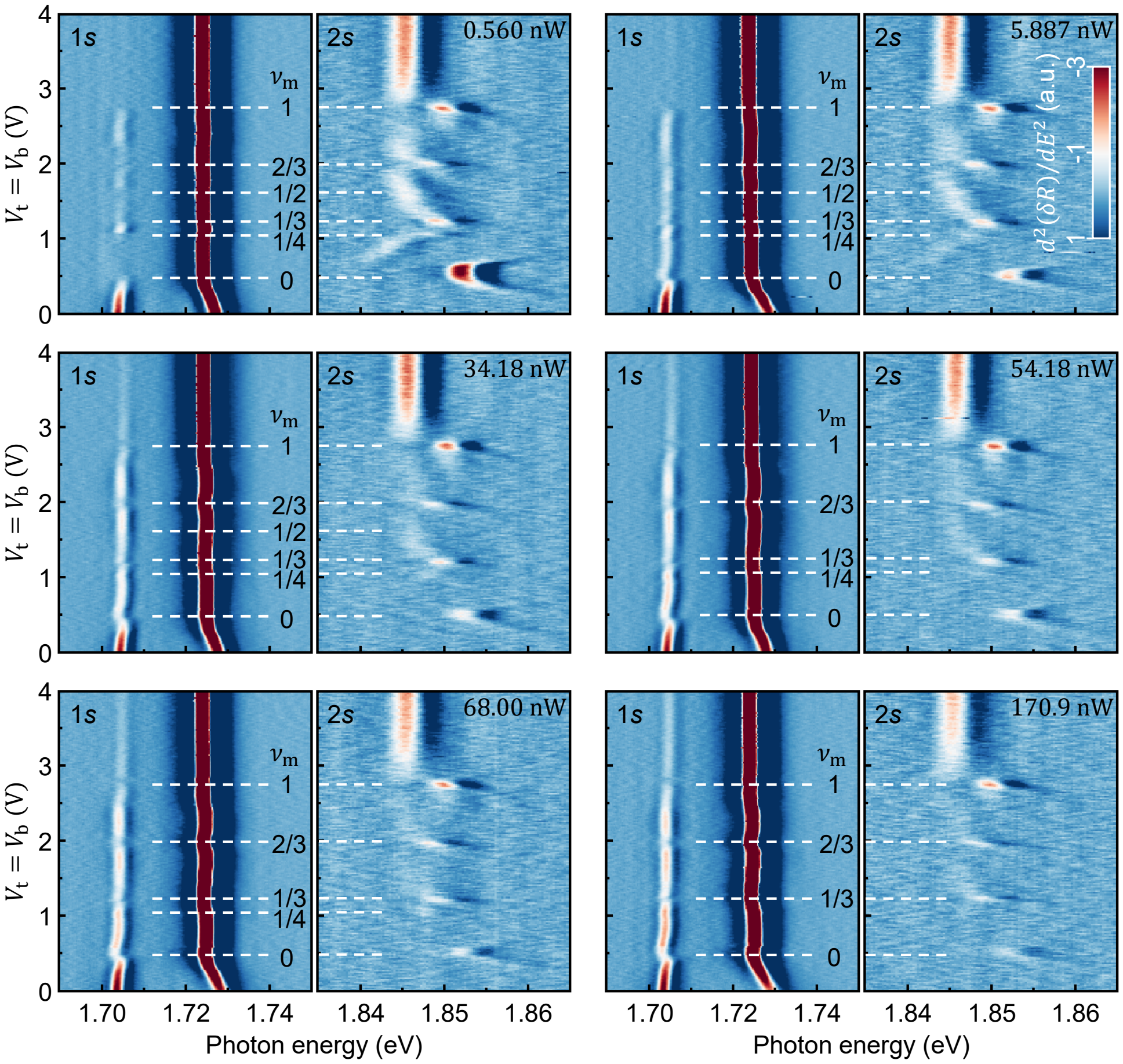

Fig. S9. Gate dependent $d^2(\delta R)/dE^2$ spectra at varying pump powers, corresponding to the 1*s* and 2*s* excitons of the $WSe_2$ monolayer, respectively. The correlated insulating states at integer and fractional fillings are indicated by the white dashed lines.

## 10. Experimental calibration of the effective photoinduced hole density

A simple estimate based on an assumed excitonic lifetime does not directly determine the steady-state density of the charge-separated population responsible for the positive-trion response [S3]. Recent experiments on hBN-separated TMD heterostructures have demonstrated microsecond-scale lifetimes for spatially separated interlayer electron–hole states [S4, S5]. These findings support the possibility of a long-lived charge-separated population, but do not determine its lifetime in our device.

To estimate the relevant carrier density without assuming a lifetime or charge-separation efficiency, we use the positive-trion spectral weight to obtain an empirical estimate of the effective photoinduced hole density. At each pump power, we independently calibrate the integrated $A^+$ spectral weight against the gate-induced hole density in the electrostatically hole-doped regime of the same $WSe_2$ monolayer. We then apply the corresponding calibration to the $A^+$ spectral weight measured in the nominally charge-neutral regime at the same pump power to estimate the effective photoinduced hole density [Fig. S10].

Using the calibration obtained at 13.6 nW, we estimate an effective photoinduced hole density of approximately $4.5 \times 10^{10}\ \mathrm{cm}^{-2}$ at this pump power. Applying the respective calibrations obtained at 0, 68, and 170 nW yields the gate-dependent effective photoinduced hole densities shown in Fig. S10(e). Here, 0 nW denotes the white-light-probe-only condition without the additional 633 nm pump. The overall effective hole density increases substantially with pump power, reaching values of order $10^{11}\ \mathrm{cm}^{-2}$ at the higher pump powers. Because the optically driven system is nonequilibrium, this calibration should be regarded as an empirical estimate of the effective hole density rather than an absolute carrier-density measurement.

For comparison, the experimentally determined moiré density is $n_0 = 2.7 \times 10^{12}\ \mathrm{cm}^{-2}$ (Note 2). The experimentally inferred effective photoinduced hole density therefore corresponds to only a few percent of one carrier per moiré unit cell over the measured pump-power range. The broad positive-trion response alone does not establish the filling range of a hybrid-layer generalized Wigner crystal or Mott insulator. In particular, the appearance of the positive trion just past $\nu_{\mathrm{m}} = 2/3$ does not by itself imply a photoinduced carrier density approaching one third of the moiré density.

The broader positive-trion response at higher pump powers is consistent with the increased effective photoinduced hole density inferred from the spectral-weight calibration. The positive-trion spectral weight provides an optical probe of the resulting nonequilibrium hole population in $WSe_2$, whereas the role of the moiré correlations is revealed by the strong filling dependence of this response. Within the proposed picture, vacancy-like holes in the moiré layer can assist partial charge separation through interlayer Coulomb attraction away from the correlated fillings. At the fractional and integer correlated fillings, the reduced compressibility of the moiré layer may limit its charge rearrangement in response to photoexcitation. Such a limitation could suppress interlayer-Coulomb-assisted charge separation, providing a possible explanation for the pronounced minima in the $WSe_2$ positive-trion response.

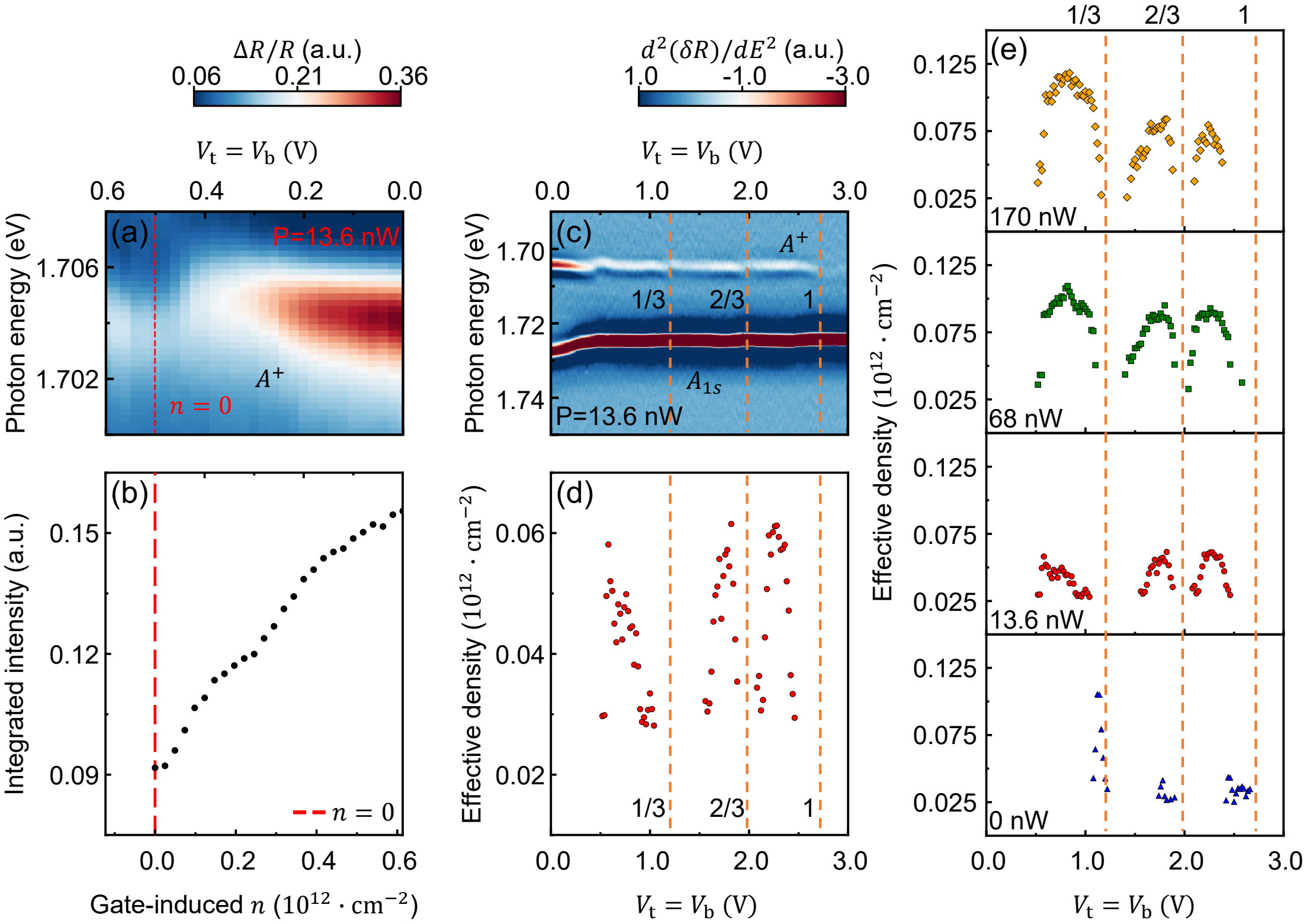

Fig. S10. Effective photoinduced hole density estimated from the $WSe_2$ positive-trion spectral weight. (a) Gate dependent reflection-contrast map of the $WSe_2$ positive trion $A^+$ under 633 nm pumping at $P = 13.6\ \text{nW}$. The red dashed line marks the charge-neutral reference $n = 0$. (b) Integrated $A^+$ spectral weight versus gate-induced hole density in electrostatically hole-doped $WSe_2$, providing the calibration at 13.6 nW. (c) Gate dependent $d^2(\delta R)/dE^2$ spectra of the $WSe_2$ 1*s* exciton under additional 633 nm laser pumping at $P = 13.6\ \text{nW}$. (d) Effective photoinduced hole density versus gate voltage at $P = 13.6\ \text{nW}$. Orange dashed lines mark $\nu_{\text{m}} = 1/3$, $2/3$, and $1$ from left to right. (e) Corresponding densities at $P = 0, 13.6, 68, 170\ \text{nW}$, using a separate calibration at each power. $P = 0$ denotes the white-light-probe-only condition without the additional 633 nm pump.

## 11. Pump energy dependence of the hybrid-layer correlated response

We performed measurements with different pump photon energies to examine how an additional laser pump modifies the $WSe_2$ positive trion response. This measurement helps identify whether the pump response originates mainly from hot excitonic/electron-hole populations generated in $WSe_2$, or from generic defect charging and hBN photodoping [Fig. S11]. Under 633 nm and 660 nm excitation, the positive trion response in $WSe_2$ is clearly enhanced relative to the white light only response. In particular, 660 nm excitation can efficiently generate an intralayer excitonic/electron-hole population in $WSe_2$ while remaining below the $WS_2$ intralayer exciton resonance. In contrast, under 752 nm excitation, which excites the $MoSe_2$-related resonance but does not efficiently excite $WSe_2$, the original positive trion response induced by the white light probe is weakened as the pump power increases. Under 810 nm excitation, which is below the intralayer exciton resonances of $WSe_2$, $MoSe_2$, and $WS_2$, the positive trion response remains nearly unchanged from the white light only case.

These results show that the pump induced modification of the positive trion response is not a generic photodoping effect. If the pump response originated from hBN photodoping or nonspecific defect charging, it would not be expected to depend so strongly on whether the additional pump can excite the $WSe_2$ intralayer transition. The weakening of the signal under 752 nm excitation also indicates that photoexcitation of the $MoSe_2$ moiré layer alone does not enhance the $WSe_2$ positive trion response. Instead, the hot excitonic/electron-hole population generated mainly in the $MoSe_2$ layer may disturb the hybrid layer correlated response or modify the moiré charge environment, leading to a reduced $WSe_2$ positive trion signal. The negligible change under 810 nm excitation further argues against direct optical generation of interlayer excitons as the dominant mechanism for enhancing the positive trion response.

Therefore, the pump photon energy dependence supports our interpretation that the additional enhancement of the $WSe_2$ positive trion response originates mainly from hot excitonic/electron-hole populations generated in $WSe_2$. The moiré layer then helps stabilize partial charge separation through interlayer Coulomb coupling to vacancy-like holes in the moiré layer.

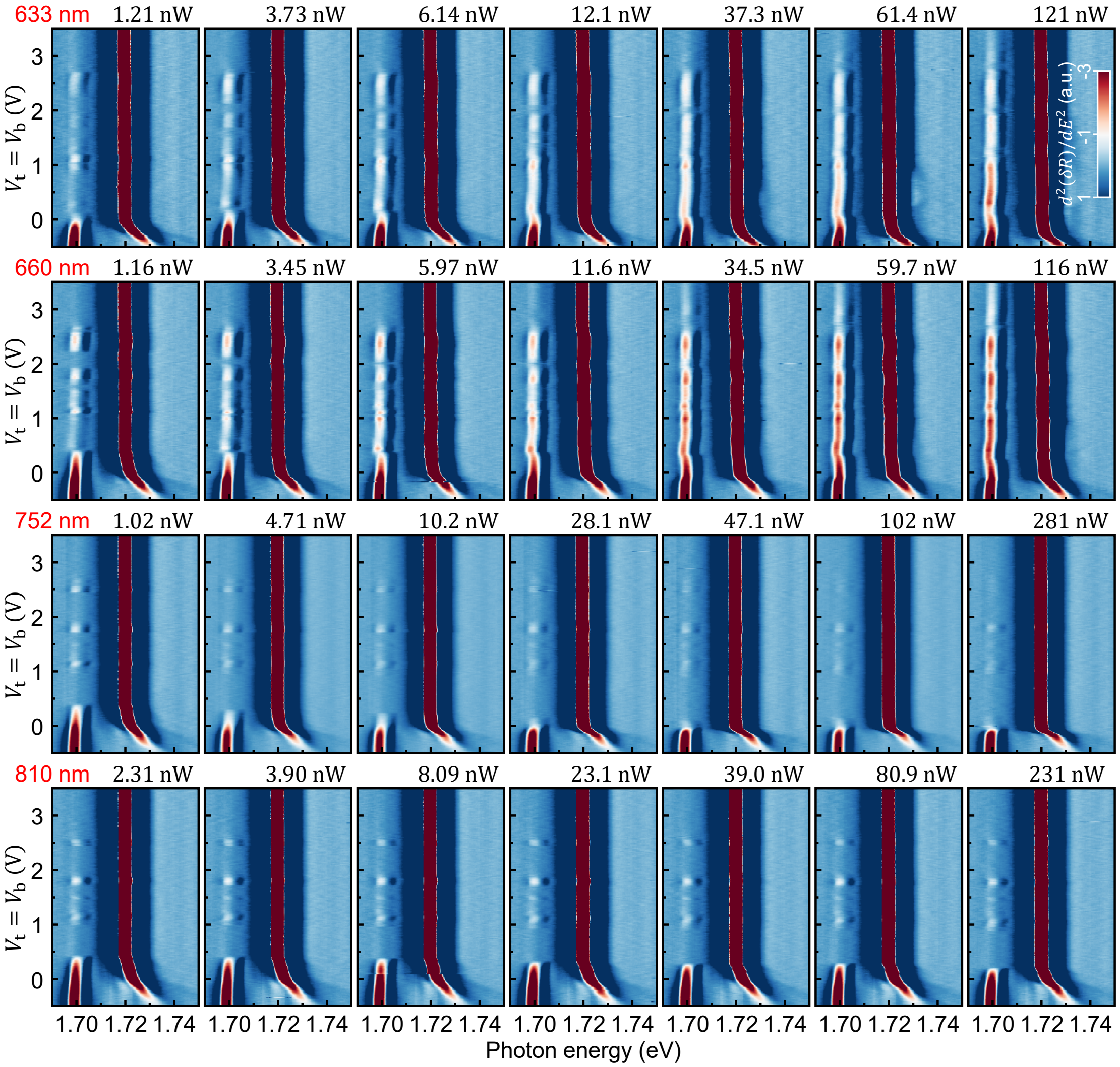

Fig. S11. Pump photon energy dependence of the positive trion response. Gate dependent $d^2(\delta R)/dE^2$ spectra measured under additional 633 nm, 660 nm, 752 nm, and 810 nm pump excitation. The positive trion response is already present in the white light only measurement. Additional 633 nm and 660 nm excitation enhances the positive trion response, 752 nm excitation weakens the original white light induced response, and 810 nm excitation produces no clear change.

## 12. Moiré excitons with and without laser pumping

To examine whether laser pumping changes the moiré filling assignment, we compare the gate dependent $d^2(\delta R)/dE^2$ spectra of the $MoSe_2$ moiré layer measured with and without laser pumping in Fig. S12. The results show that laser pumping does not induce any observable shift of either integer or fractional filling positions [Fig. S12]. This demonstrates that the optical pump does not qualitatively modify the filling factor assignment.

Furthermore, simple pump induced heating and screening effects are unlikely to account for the observed enhancement. The experimentally inferred effective photoinduced hole density remains well below the moiré density, while the integer and fractional filling positions show no observable shift under optical pumping. More importantly, the hybrid-layer correlated features are suppressed with increasing temperature but enhanced under laser pumping, indicating opposite trends for thermal and optical excitation. This behavior indicates that the observed enhancement is unlikely to be caused by pump induced heating or simple screening, but instead supports a nonequilibrium mechanism driven by optically generated hot excitonic/electron-hole populations.

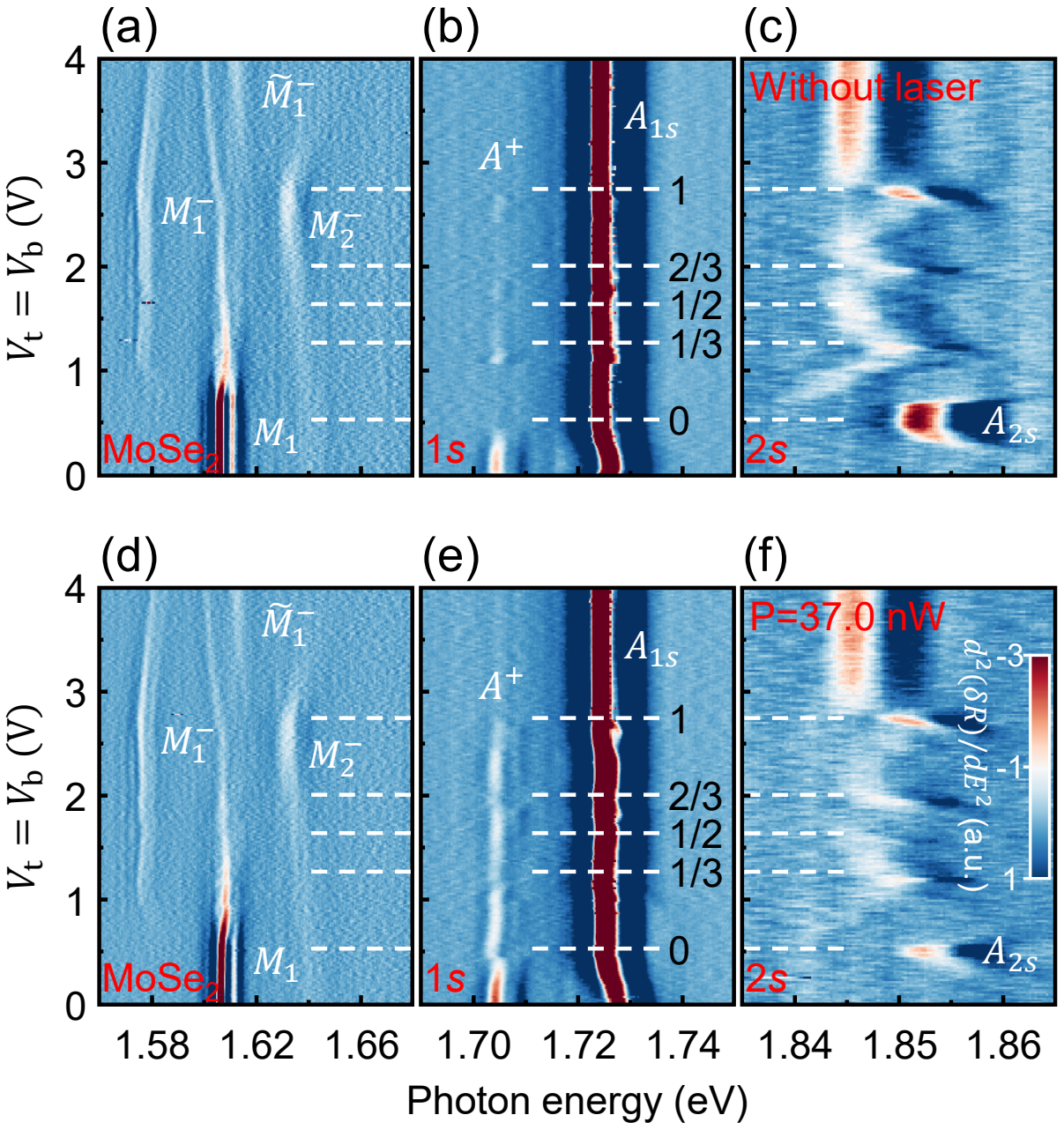

Fig. S12. (a-c) Gate dependent $d^2(\delta R)/dE^2$ spectra of the $MoSe_2$ moiré exciton (a), the 1*s* exciton (b), and the 2*s* exciton (c) of the $WSe_2$ monolayer without laser pumping. (d-f) Gate dependent $d^2(\delta R)/dE^2$ spectra of the $MoSe_2$ moiré exciton (d), the 1*s* exciton (e), and the 2*s* exciton (f) of the $WSe_2$ monolayer under 633 nm laser pumping with 37.0 nW power.

## 13. Temperature dependence of the $WSe_2$ monolayer positive trion

We investigate the temperature dependence of the filling-selective optically induced hybrid-layer response using the $WSe_2$ positive trion response [Fig. S13]. In the absence of optical pumping, the discrete positive trion features vanish at around $T = 6$ K. In contrast, the characteristic temperature at which these features disappear increases markedly under laser excitation. Specifically, at a pump power of 3.72 nW, the filling-selective positive trion feature associated with the moiré Mott filling remains observable up to $T = 22$ K, demonstrating a substantial enhancement of the characteristic temperature scale under optical pumping.

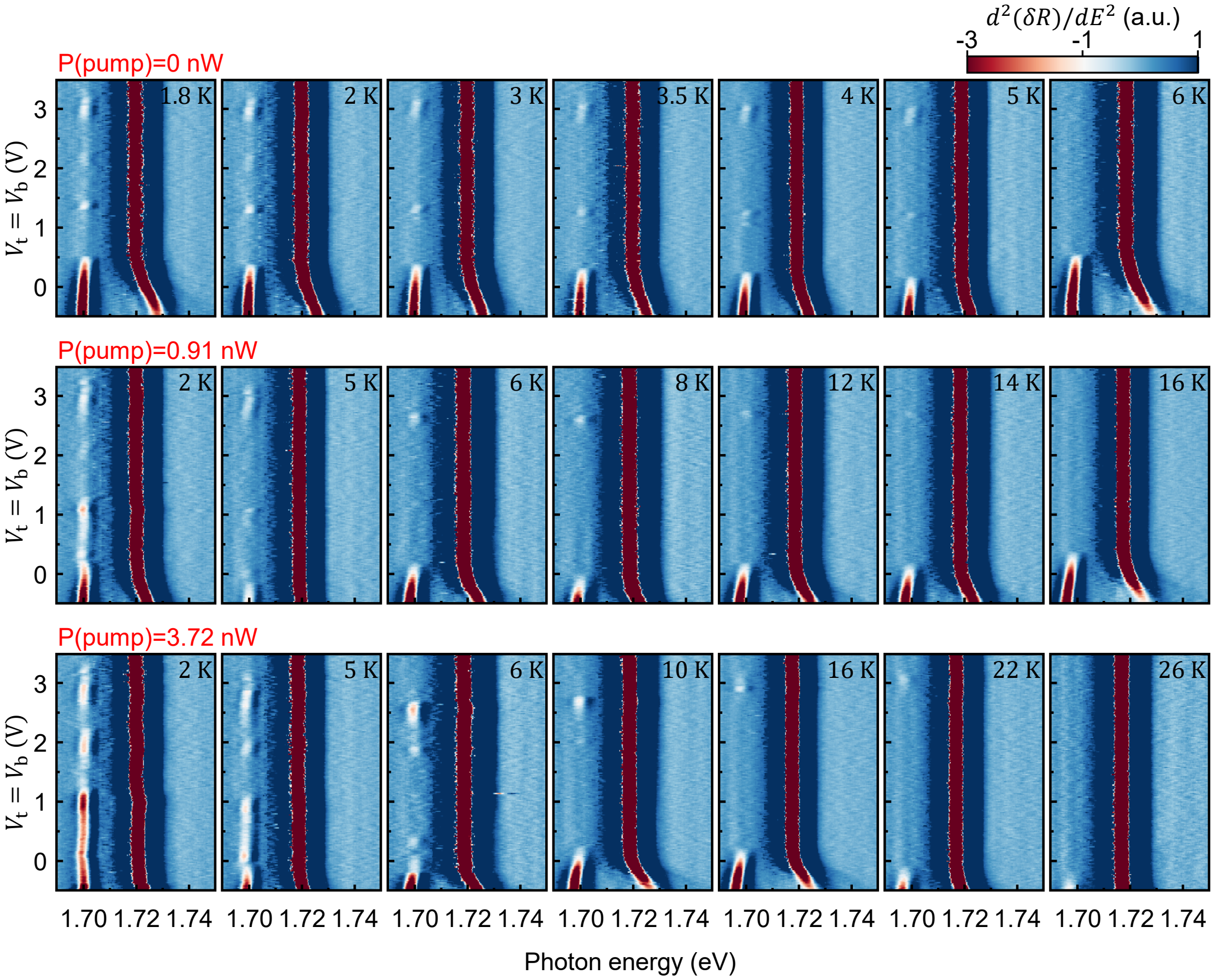

Fig. S13. Temperature dependence of the filling-selective optically induced hybrid-layer response in Device 1.

## 14. hBN thickness dependence of the hybrid-layer correlated response

We performed measurements on an additional device (Device 3) with a thicker hBN spacer of approximately 6 nm, which allows us to examine the effect of reduced interlayer coupling on the filling-selective optically induced hybrid-layer response. Figure S14 shows the gate dependent second derivative of the reflection contrast $d^2(\delta R)/dE^2$, for the $MoSe_2$ moiré excitons (a) and the $WSe_2$ $A_{1s}$ exciton (b) in Device 3. With the increased hBN spacer thickness, the filling-selective influence of the moiré layer on $WSe_2$ is strongly reduced [Fig. S14]. Consequently, $WSe_2$ exhibits optical characteristics similar to those of an isolated monolayer [S6]. Under these measurement conditions, no discrete positive-trion resonances are resolved in $WSe_2$ in Device 3 [Fig. S14(b)], indicating that the filling-selective optically induced hybrid-layer response is strongly suppressed or absent.

The difference between the 3.4 nm and 6 nm hBN devices can be understood by distinguishing the spatially averaged electrostatic coupling from the spatially modulated potential generated by the moiré layer. The spatially averaged capacitive field can remain appreciable over several nanometers and mainly contributes to the overall electrostatic potential. However, the filling-selective optical response of the $WSe_2$ exciton/trion is expected to be sensitive to the electrostatic modulation at the moiré scale or fractional charge order scale, produced by the correlated charge texture in the moiré layer.

The spatial smoothing of such a periodic electrostatic modulation follows directly from the standard solution of Laplace’s equation in the charge-free hBN spacer. A spatial Fourier component of the electrostatic potential with reciprocal vector $G$ decays away from the source layer as [S7, S8]

$$V_G(d) = V_G(0)e^{-|G|d} \tag{4}$$

where $d$ is the hBN spacer thickness. Thus, the spatially uniform component corresponds to the long-wavelength capacitive field and is not exponentially reduced, whereas the moiré-scale components with nonzero $G$ are rapidly smoothed across the hBN spacer.

For the $MoSe_2/WS_2$ moiré layer, the primary moiré reciprocal lattice vector is

$$G_{\mathrm{M}} = \frac{4\pi}{\sqrt{3}a_{\mathrm{M}}} \tag{5}$$

where $a_{\mathrm{M}}$ is the moiré period. At fractional fillings such as $\nu_{\mathrm{m}} = 1/3$ and $2/3$, the correlated charge texture can have a longer $\sqrt{3} \times \sqrt{3}$ real-space periodicity. For this estimate, we use a representative moiré period of $a_{\mathrm{M}} = 8\ \mathrm{nm}$ rather than the period inferred from the experimentally calibrated moiré density. This larger period gives a smaller reciprocal vector and hence a conservative estimate of the spatial attenuation. The characteristic reciprocal vector of the fractional charge-order modulation is

$$G_{\mathrm{frac}} = \frac{G_{\mathrm{M}}}{\sqrt{3}} \approx 0.524\ \mathrm{nm}^{-1} \tag{6}$$

Using this value, the relative amplitude of the fractional charge order electrostatic modulation is

$$\frac{V_G(d)}{V_G(0)} = e^{-G_{\mathrm{frac}}d} \tag{7}$$

Using this estimate and taking the thickness of one hBN layer as 0.33 nm, the relative amplitude $e^{-G_{\mathrm{frac}}d}$ is about 0.27 for a 2.5 nm spacer, 0.17 for a 3.4 nm spacer, and 0.043 for a 6 nm spacer, as shown in Fig. S15. This means that the electrostatic modulation at moiré scale or fractional charge order scale is strongly smoothed when the hBN spacer thickness is increased to 6 nm. This provides a natural explanation for why the filling-selective positive trion response is strongly suppressed or absent in the 6 nm device, even though the spatially averaged capacitive coupling alone would not suggest such a dramatic change.

We also measured a thinner spacer device with about 2.5 nm hBN (Device 4). The 2.5 nm device shows filling-selective positive-trion features similar to those observed in the 3.4 nm devices. The characteristic temperature scale is also comparable [Fig. S13 and Fig. S16]. This behavior is consistent with the spatial smoothing picture. The factor $e^{-G_{\mathrm{frac}}d}$ should be viewed as an indicator of the amplitude of the moiré scale electrostatic modulation reaching the $WSe_2$ layer, rather than as a direct prediction of the positive trion intensity or transition temperature. Once the interlayer electrostatic modulation is sufficiently strong to enable the optically induced hybrid-layer response, further reducing the hBN thickness is not expected to enhance the optical signal or the temperature scale linearly.

In this regime, the observed temperature scale is likely limited by other energy scales, including the stability of the moiré generalized Wigner crystal or Mott insulating state, disorder, screening, and the relaxation dynamics of the photoinduced hot excitonic/electron-hole population. In addition, reducing the hBN thickness can also enhance competing processes such as interlayer recombination, residual tunneling, or charge transfer relaxation, which may partially compensate for the increased Coulomb coupling. Therefore, the similar behavior of the 2.5 nm and 3.4 nm devices suggests that further reducing the spacer thickness does not substantially enhance the observed response, whereas the 6 nm spacer spatially smooths the moiré scale electrostatic modulation below the level required to produce a clear filling-selective positive trion response.

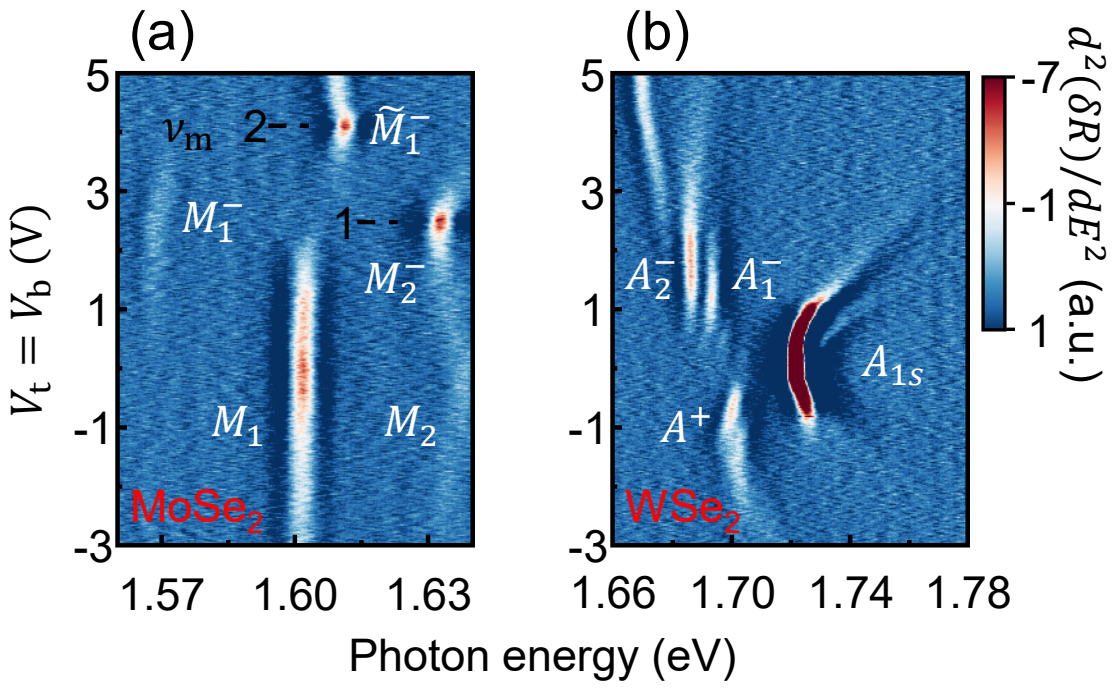

Fig. S14. Gate dependent $d^2(\delta R)/dE^2$ spectra of the $MoSe_2$ moiré excitons (a) and the $A_{1s}$ exciton of the $WSe_2$ monolayer (b) in Device 3 with a 6 nm hBN spacer, measured under white-light illumination without additional laser pumping along $V_t = V_b$.

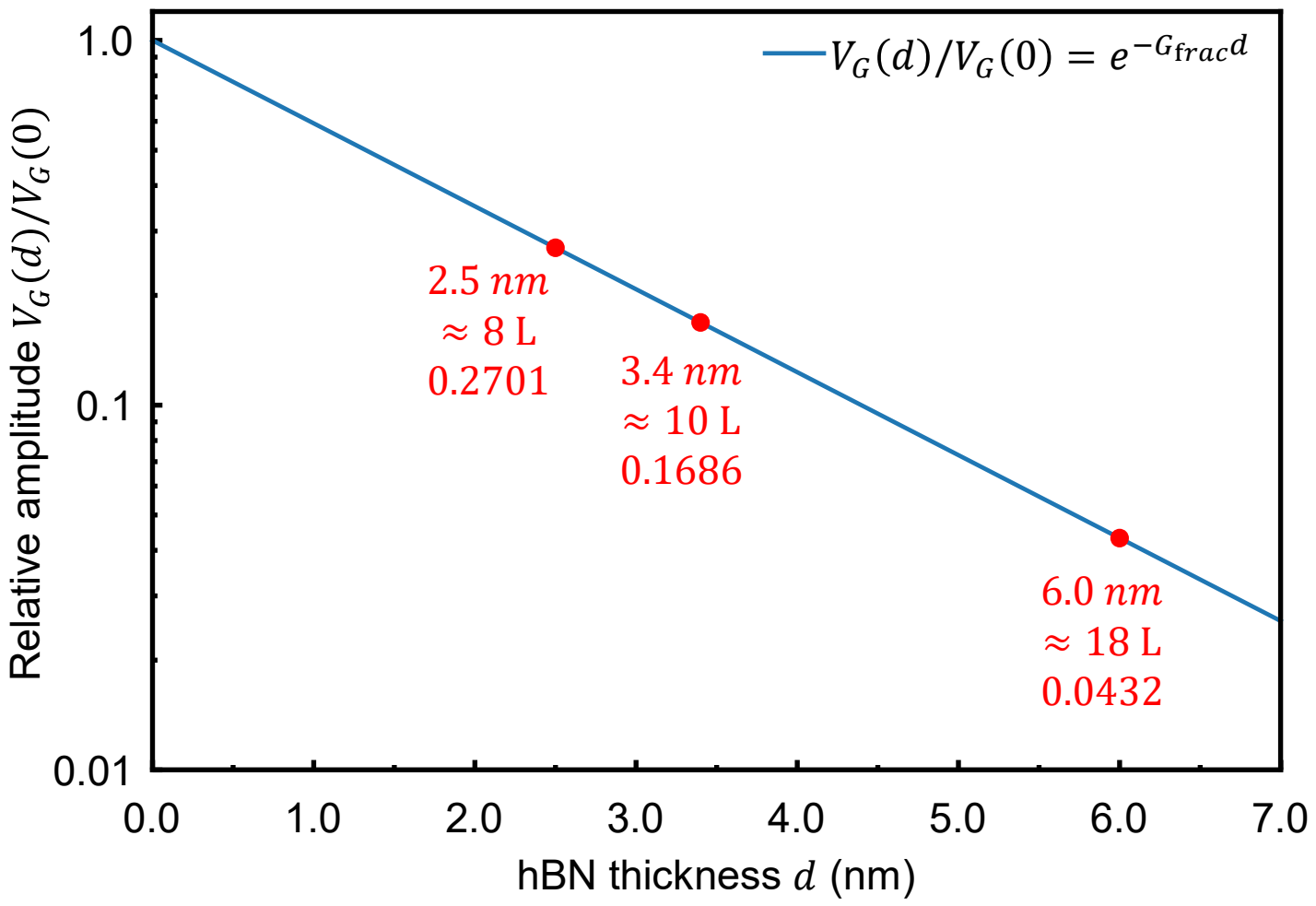

Fig. S15. Spatial smoothing of the moiré scale electrostatic modulation across the hBN spacer. The relative amplitude of a spatial Fourier component of a periodic electrostatic potential is estimated as $V_G(d)/V_G(0) = e^{-|G|d}$. For fractional charge order modulation at $\nu_m = 1/3$ and $2/3$, we use $G_{\mathrm{frac}} = G_{\mathrm{M}}/\sqrt{3} \approx 0.524\ \mathrm{nm}^{-1}$, obtained from $a_{\mathrm{M}} = 8$ nm. Red markers denote the hBN spacer thicknesses used in the devices.

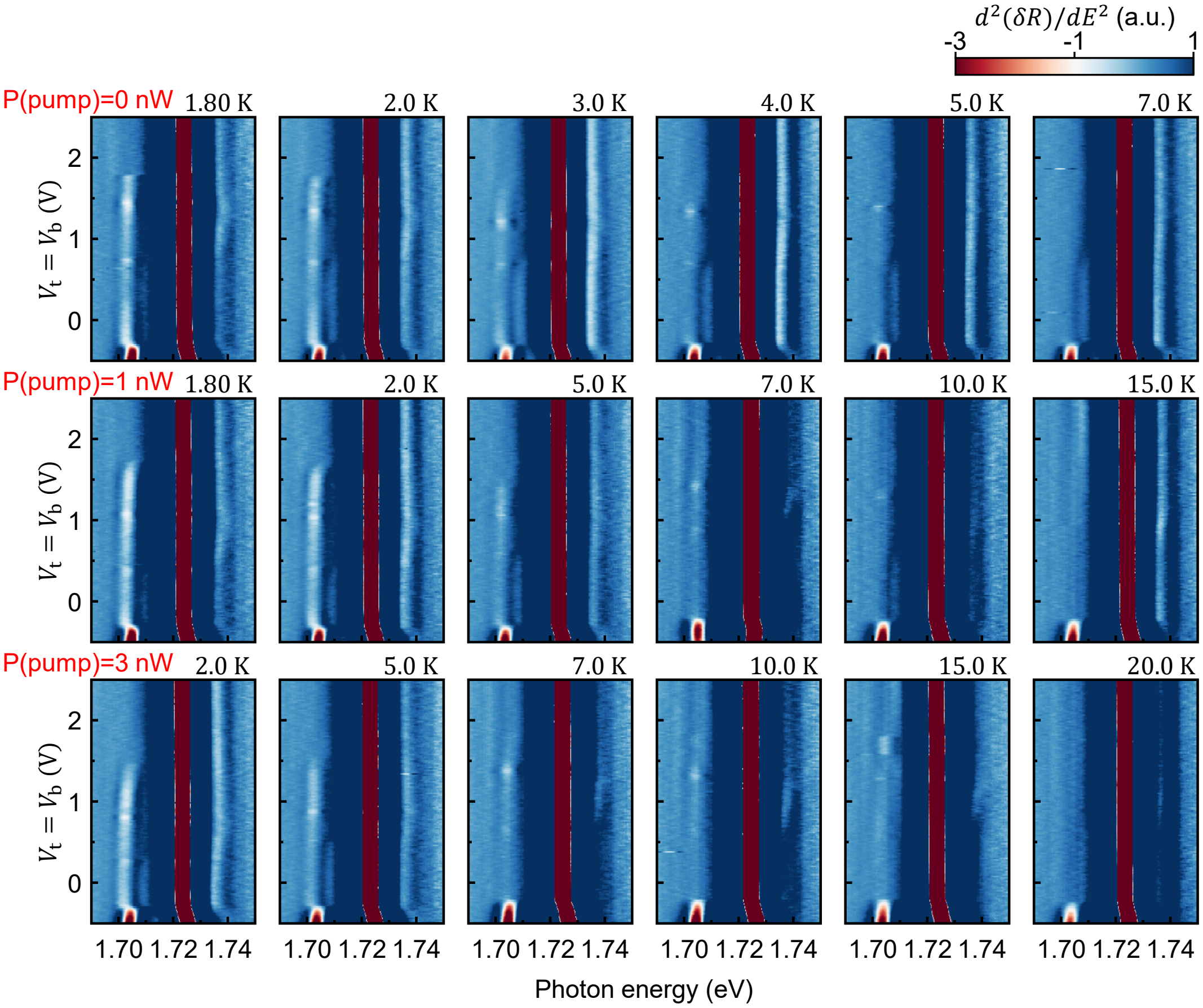

Fig. S16. Temperature dependence of the filling-selective optically induced hybrid-layer response in Device 4 with 2.5 nm hBN spacer.